%% file: main.tex
\documentclass[preprint,12pt]{elsarticle}
\usepackage{graphicx}
\usepackage{amsmath,amssymb}
\usepackage{booktabs}
\usepackage{siunitx}
\usepackage{hyperref}
\usepackage{listings}
\usepackage{xcolor}
\usepackage{tikz}
\usetikzlibrary{positioning, shapes.geometric, arrows.meta}

\journal{Computer Physics Communications}

\begin{document}

\begin{frontmatter}

\title{Fast multi-GPU time integration for finite-difference and finite-element micromagnetics: stray-field extrapolation and a matrix-free implicit solver in JAX}

\author[univie]{Dieter Suess\corref{cor1}}
\ead{dieter.suess@univie.ac.at}
\author[univie]{Robert Kraft}
\author[univie]{Florian Bruckner}
\author[univie]{Claas Abert}
\cortext[cor1]{Corresponding author.}

\address[univie]{Physics of Functional Materials, Faculty of Physics,
University of Vienna, 1090 Vienna, Austria}

\begin{abstract}
We present two time-integration methods for GPU micromagnetics and their
implementation in \texttt{jaxmag}, a JAX framework with a
finite-difference (FD, FFT stray field) and a finite-element (FE,
fast-multipole-method (FMM) stray field) backend behind one Python interface.
First, for explicit integration the stray field is evaluated once per attempted
Dormand--Prince~5(4) step and extrapolated linearly across the stages,
reducing seven stray-field evaluations per step to one.  With a fully fused
\texttt{lax.while\_loop} integrator the FD backend integrates the $\mu$MAG
Standard Problem~4 at \SI{1}{\nano\meter} resolution in \SI{11.0}{\second}
of pure run time on a single GPU (NVIDIA B200), $2.5\times$ faster than
mumax3 on the same card at step counts within 3\,\%.
Second, for stiff problems an implicit integrator based on the numerical
differentiation formulas (NDF) solves its Newton systems
matrix-free by the generalized minimal residual method (GMRES), with the
short-range Jacobian of the underlying
operator splitting used as the Newton operator itself.  No stray-field
evaluation occurs inside the Krylov loop and no Newton matrix is ever
assembled.
On the FE backend this implicit integrator beats the explicit one already on
Standard Problem~4
(\SI{37.8}{} vs \SI{54.8}{\second}, 2\,508 vs 35\,489 FMM calls), and on a stiff
hard/soft bilayer (FD backend) it is up to $19\times$ faster than mumax3.  With
block-Jacobi preconditioning it completes a \SI{1.01}{\micro s} hysteresis
sweep $32\times$ faster (\SI{0.31}{h} vs \SI{10.0}{h}, $268\times$
fewer steps).
The sharded FFT extends the FD backend to 216 million cells on eight GPUs
(\SI{12.2}{\second} per nanosecond, $27\times$ faster than mumax3 on one GPU)
and to Landau--Lifshitz--Gilbert (LLG) dynamics at $10^9$ cells.
\end{abstract}


\end{frontmatter}

\section{Introduction}
\label{sec:intro}

Micromagnetic simulations solve the Landau--Lifshitz--Gilbert (LLG) equation
to predict the time evolution of the magnetization vector field~$\mathbf{m}(\mathbf{r}, t)$
in ferromagnetic materials.
For the explicit time-integration schemes used by most micromagnetic
codes, the dominant computational cost is the evaluation of the
demagnetization (stray) field at every Runge--Kutta stage: a global
convolution requiring $O(N \log N)$ operations via the fast Fourier
transform (FFT) for structured grids or $O(N)$ for unstructured meshes,
e.g.\ via the fast multipole method (FMM); hybrid FEM--BEM formulations
with $\mathcal{H}$-matrix compression, tree codes and non-uniform FFTs
are common alternatives.  Implicit schemes shift the
balance---the stray field then enters only through the Newton
residuals---but when the Krylov solver works on the exact Jacobian,
every Jacobian--vector product re-evaluates it as well.

Existing micromagnetic codes such as OOMMF~\cite{oommf},
mumax3~\cite{mumax3}, magnum.np~\cite{magnumnp},
magnum.af~\cite{magnumaf} and NeuralMag~\cite{neuralmag} on the
finite-difference side, and FEMME~\cite{suess2002} and
feeLLGood~\cite{feellgood} (classical CPU finite-element codes),
magnum.pi (the successor of magnum.fe~\cite{magnumfe}),
TetraMAG~\cite{tetramag},
TetraX~\cite{tetrax} and CuPyMag~\cite{cupymag} on the finite-element side,
typically support either discretization, but not both within a single
framework.  NeuralMag, a nodal finite-difference code with PyTorch and
JAX backends designed for inverse problems, is the closest prior work to
a JAX-based framework.
Multi-GPU parallelism for FFT-based demagnetization requires careful
handling of distributed transposes, and scaling beyond a single GPU
remains challenging.

On the time-integration side, existing codes re-evaluate the
demagnetization field at every Runge--Kutta stage---six per step in
mumax3's RK45~\cite{mumax3} with first-same-as-last (FSAL) stage reuse,
and likewise in
magnum.np~\cite{magnumnp} and OOMMF~\cite{oommf}---so the global FFT
or FMM dominates the step cost several-fold.  Boris is the exception:
it extrapolates the demag field across the stages~\cite{lepadatu2022},
an approach we adopt in Sec.~\ref{sec:extrap}.  Implicit finite-element
codes (FEMME~\cite{suess2002}, magnum.pi) rely on CVODE-style backward
differentiation formulas (BDF) with
assembled sparse operators and ILU preconditioning on the
CPU~\cite{sundials}.  \texttt{jaxmag}
instead runs both paths entirely on the GPU, matrix-free and without
per-iteration assembly: the explicit path evaluates the demag field once per
step and extrapolates it across the stages inside a single compiled XLA
program, and the implicit path solves the approximate Newton system with
the short-range Jacobian~\cite{suess2002} \emph{as} the operator.
In the original preconditioned time-integration scheme of
Suess~et~al.~\cite{suess2002} (by one of the present authors) the same
short-range operator served only as a preconditioner of the exact Newton
system, so every Krylov iteration still cost one stray-field evaluation.
Here the stray field enters only through the ${\approx}2$ Newton
residuals per step; Sec.~\ref{sec:bdf} details and quantifies the
difference.

A related line of work avoids most stray-field evaluations by
implicit--explicit (IMEX) and semi-implicit integrators, which treat the
stiff exchange term implicitly and the smoothly varying stray field
explicitly: the Gauss--Seidel projection method of Wang, Garc\'ia-Cervera
and E~\cite{wang2001}, IMEX midpoint and second-order IMEX-type schemes
with convergence guarantees~\cite{praetorius2018,difratta2020}, and,
parallel in time, the SDC/PFASST integrators of
Kraft~et~al.~\cite{kraft2024}, which include IMEX variants.  These
methods fix the time discretization to a specific, typically first- or
second-order scheme; the approach taken here instead keeps standard
adaptive production integrators---Dormand--Prince~5(4) and the numerical
differentiation formulas (NDF~\cite{shampine1997}, a refinement of the
BDF family)---and
removes the stray-field cost inside them, by stage extrapolation in the
explicit case and by the short-range Newton operator in the implicit
case.

We present \texttt{jaxmag}, a micromagnetic framework built on JAX~\cite{jax2018github}
with the following contributions:
\begin{enumerate}
\item \emph{Demag extrapolation}: linear extrapolation of the expensive
      demagnetization field across Runge--Kutta stages~\cite{lepadatu2022}, reducing the
      cost from 7 FFT/FMM evaluations to 1 per attempted step.
\item \emph{Matrix-free implicit integration}: an NDF/BDF solver (orders 1--5; 1--2 used here) whose
      Newton--GMRES (generalized minimal residual~\cite{saadschultz1986})
      iterations involve no stray-field evaluation and no
      assembled Newton matrix (the short-range Jacobian of the
      splitting of Ref.~\cite{suess2002} as the Newton operator),
      running unchanged on the FD and FE backends.
\item \emph{Fused GPU integration}: the entire Dormand--Prince~5(4)
      step---seven stages, error control, acceptance/rejection, and
      step-size adaptation---runs as a single compiled XLA program
      (\texttt{jax.lax.while\_loop}) without host round-trips.
\item A \emph{unified interface}: both backends share one factory API
      (\texttt{make\_mesh}, \texttt{make\_demag},
      \texttt{make\_exchange}), enabling backend-agnostic simulation
      scripts.
\item \emph{Multi-GPU scaling}: $2\times10^{8}$ cells on eight GPUs via \texttt{shard\_map}
      with sharded FFT transposes.
\end{enumerate}

Since \texttt{jaxmag} is written entirely in JAX, every field operator
and energy is a differentiable composition of JAX primitives, and the
framework relies on this internally: the FE exchange field is obtained
by automatic differentiation of the nodal energy, and the short-range
Jacobian--vector products of the implicit solver
(Sec.~\ref{sec:bdf}) by forward-mode differentiation
(\texttt{jax.jvp}) of the field operators.  At present the framework
is differentiable with respect to the magnetization $\mathbf{m}$;
gradients of static objectives are part of the public API.
Differentiation with respect to material parameters such as the
exchange constant requires passing them as runtime arguments to the
compiled kernels instead of fixing them at build time, and is planned.

\section{Methods}
\label{sec:methods}

\subsection{LLG equation}

The Landau--Lifshitz--Gilbert equation in the explicit
Landau--Lifshitz form reads
\begin{equation}
\frac{\partial \mathbf{m}}{\partial t}
= -\frac{\gamma_0}{1+\alpha^2}
\left( \mathbf{m}\times\mathbf{H}_\mathrm{eff}
     + \alpha\, \mathbf{m}\times(\mathbf{m}\times\mathbf{H}_\mathrm{eff})
\right),
\label{eq:llg}
\end{equation}
where $\gamma_0 = \SI{2.211e5}{\meter\per\ampere\per\second}$
is the gyromagnetic ratio multiplied by $\mu_0$ ($\gamma_0=\mu_0|\gamma_e|$), $\alpha$ is the Gilbert damping parameter,
and $\mathbf{H}_\mathrm{eff}$ is the effective field, the variational
derivative of the total energy,
\begin{equation}
\mathbf{H}_\mathrm{eff}
= -\frac{1}{\mu_0 M_\mathrm{s}}\,\frac{\delta E}{\delta \mathbf{m}}
= \frac{2A}{\mu_0 M_\mathrm{s}}\,\Delta\mathbf{m}
+ \frac{2K_1}{\mu_0 M_\mathrm{s}}\,(\mathbf{m}\cdot\mathbf{u})\,\mathbf{u}
+ \mathbf{H}_\mathrm{demag} + \mathbf{H}_\mathrm{ext} + \dots,
\label{eq:heff}
\end{equation}
with the exchange constant $A$, the saturation magnetization
$M_\mathrm{s}$, and (for the uniaxial case shown) the anisotropy
constant $K_1$ with easy axis $\mathbf{u}$.  The exchange term
motivates the Laplacian discretizations of the following subsections;
the demagnetization field $\mathbf{H}_\mathrm{demag}$ dominates the
computational cost.

\subsection{Finite-difference backend}
\label{sec:fd}

The FD backend discretizes the magnetization on a regular grid of
$N_x \times N_y \times N_z$ cuboid cells with cell size
$\Delta x \times \Delta y \times \Delta z$.
The exchange field is computed via the standard 7-point finite-difference
Laplacian stencil (six nearest neighbours).  The remaining field
terms---uniaxial and cubic
magnetocrystalline anisotropy, bulk and interfacial Dzyaloshinskii--Moriya
interaction (DMI), and the Zeeman
field---are pointwise or nearest-neighbour stencils whose parameters
($K_1$, $K_2$, easy axis, $D$, $M_\mathrm{s}$) may vary per cell; they are fused
into the same right-hand-side kernel and their cost is negligible
compared with the FFT convolution.  Jumps of $A$ and $D$ between regions,
and the DMI boundary condition at free surfaces, are taken into account
by ghost points on the cell faces (\ref{app:ghost}); for
continuous $D$ the scheme reduces to the standard harmonic-mean exchange
coupling between neighbouring cells.
The demagnetization field is evaluated as a discrete
convolution with the Newell demagnetization tensor~\cite{newell1993},
computed via zero-padded FFTs.  The transforms are applied axis by axis
and the zero padding is introduced only where it is needed: the real
transform along $z$ runs over the unpadded $x$/$y$ rows, the $y$ and $x$
transforms pad their own axis implicitly, the inverse crops after each
axis, and a singleton $z$ axis ($N_z=1$) is not transformed at all.
Because the unused kernel offsets $|i|\ge N$ are zeroed, the Newell
kernel is exactly symmetric (cf.\ the kernel symmetries exploited in
OOMMF~\cite{oommf}) and its Fourier transform real, so the six
kernel components are stored as real \texttt{float32} arrays (half the
memory of complex kernels).  Compared with padding the whole field
first, one stray-field evaluation on a $100^3$ cube takes 0.59 instead of
1.09\,ms on the B200 (0.17 vs 0.23\,ms for the $500\times125\times3$ grid of
$\mu$MAG Standard Problem~4, SP4; single-call timings); the results agree
to $2.5\times10^{-8}$.

For multi-GPU parallelism, the grid is sharded along the $x$-axis
across $N_\mathrm{dev}$ devices.  The FFT is performed axis-by-axis: local 1D
FFTs along $y$ and $z$ require no communication, while the 1D FFT
along the sharded $x$-axis uses an all-to-all transpose implemented
via \texttt{jax.shard\_map}, JAX's SPMD primitive that runs a function
on the per-device shards of an array and makes cross-device collectives
such as the all-to-all explicit.

\subsection{Finite-element backend}

The FE backend uses piecewise-linear (P1) shape functions on a
tetrahedral mesh.  The exchange field is obtained as the functional
derivative of the exchange energy
\begin{equation}
E_\mathrm{ex} = \int_\Omega A(\mathbf{r})\, |\nabla \mathbf{m}|^2 \, dV,
\end{equation}
On the nodes the effective field of every energy term is defined weakly
through the G\^ateaux derivative of the energy~\cite{suess2019,abert2019},
$\delta E(\mathbf{m};\mathbf{v})
= -\int_\Omega \mu_0 M_\mathrm{s}(\mathbf{r})\,\mathbf{H}_\mathrm{eff}\cdot\mathbf{v}\,dV$
for all P1 test functions~$\mathbf{v}$.
Testing with the nodal basis functions turns the right-hand side into the
gradient of the discrete energy with respect to the nodal values,
$\delta E(\mathbf{m};\varphi_i\mathbf{e}_k) = \partial E/\partial m_{i,k}$;
lumping the mass matrix by row summation makes it diagonal,
$(\mathbf{M}_\mathrm{lumped})_{ii}
= \int_\Omega \mu_0 M_\mathrm{s}(\mathbf{r})\,\varphi_i\,dV
= \sum_{e \ni i} \mu_0 M_{\mathrm{s},e}\,V_e/4$
(the sum running over the tetrahedra attached to node~$i$), which remains
well defined when $M_\mathrm{s}$ jumps between elements; the nodal field is then
$\mathbf{H}_i = -(\mathbf{M}_\mathrm{lumped})_{ii}^{-1}\,\partial E/\partial \mathbf{m}_i$.
This weak form includes the natural boundary conditions of exchange and
DMI automatically, without any explicit surface
treatment~\cite{suess2019}.  The same holds for material
discontinuities: $A$, $M_\mathrm{s}$, $K_1$ and $D$ enter the energy element-wise,
so jumps between regions---as between the layers of the hard/soft bilayer
of Sec.~\ref{sec:spring}---satisfy the correct interface conditions
automatically.
The exchange, uniaxial-anisotropy and DMI energies are quadratic in
$\mathbf{m}$, so these fields are constant sparse operators
$\mathbf{J}_2 = -\mathbf{M}_\mathrm{lumped}^{-1}\,\partial^2 E/\partial\mathbf{m}^2$,
assembled once from the P1 geometry (${\approx}15$ non-zeros per row) and
applied as a single fused sparse matrix--vector product; the automatic
differentiation of the energy functional is used only to verify them.
The remaining terms stay outside the fused sparse operator: cubic
anisotropy, whose energy is quartic in $\mathbf{m}$, is evaluated
pointwise on the nodes with the same lumped mass, and the Zeeman field
enters directly as $\mathbf{H}_\mathrm{ext}$.
Assembling pays off: on the SP4 mesh of Sec.~\ref{sec:results}
(252\,504 nodes) one application of the assembled exchange operator takes
\SI{0.081}{\milli\second} on a B200, $7.5\times$ faster than evaluating
the same field matrix-free as the AD gradient of the energy functional
(\SI{0.605}{\milli\second}).  What
is never assembled is the Newton matrix $(\mathbf{I}-c\,\mathbf{P})$ of
Sec.~\ref{sec:bdf}.

The demagnetization field is computed via the fast multipole
method~\cite{greengard1987} using the jaxFMM
library~\cite{jaxfmm}, which evaluates the scalar
potential from volume and surface magnetic charges on the
tetrahedral mesh.  In this paper we report single-GPU results for the FE
backend; multi-GPU FE stray fields are provided by jaxFMM's sharded
evaluation~\cite{jaxfmm}.

\section{Time integration}
\label{sec:timeint}

\texttt{jaxmag} ships two integrators for Eq.~(\ref{eq:llg}) that share the same
field objects and the same mesh-agnostic interface, matched to the two
regimes of micromagnetic dynamics: an \emph{explicit} split
Dormand--Prince~5(4) method (Dopri5 in the tables) for non-stiff problems, whose expensive
demagnetization field is evaluated once per step and extrapolated across
the stages, and an \emph{implicit} NDF/BDF method for stiff problems,
whose Newton systems are solved matrix-free on the GPU without any
stray-field evaluation inside the Krylov loop.  Both run unchanged on
the FD and FE backends.

\subsection{Explicit integration (non-stiff problems)}
\label{sec:explicit}

For dynamics whose time step is set by accuracy rather than stability
--- switching, precession, SP4-type problems --- the adaptive
Dormand--Prince~5(4) pair is the method of choice; its cost is dominated
by the stray-field evaluations, which the following two techniques
reduce to one FFT/FMM call per attempted step executed inside a single
compiled XLA program.

\subsubsection{Demag extrapolation}
\label{sec:extrap}

For the Dormand--Prince~5(4) method~\cite{dormandprince1980}, each accepted step requires
seven evaluations of the right-hand side, and hence seven evaluations
of $\mathbf{H}_\mathrm{demag}$.  Since the demagnetization field
varies smoothly over one time step, it can be approximated at the
stages by polynomial extrapolation from stored exact evaluations:
linear extrapolation of the demag field was explored by
Shepherd~\cite{shepherd2015}, and Lepadatu~\cite{lepadatu2022}
generalized it to higher polynomial order and implemented it in Boris.
We adopt the simplest, linear variant ($p=1$): the field is computed only
once at the beginning of each step and extrapolated linearly
across the remaining stages:
\begin{equation}
\mathbf{H}_\mathrm{demag}(t_n + c_i \Delta t_n)
\approx \mathbf{H}_n
+ \frac{\mathbf{H}_n - \mathbf{H}_{n-1}}{\Delta t_{n-1}} \cdot c_i \Delta t_n,
\label{eq:extrap}
\end{equation}
where $\mathbf{H}_n$ is the demag field evaluated at the beginning
of step~$n$, and $c_i$ are the Butcher tableau nodes.
Equation~(\ref{eq:extrap}) reduces the expensive field evaluation from 7 to 1 per attempted
step (our Dormand--Prince implementation evaluates all seven stages and
does not reuse the last stage; mumax3's FSAL variant needs 6), i.e.\ up
to $7\times$ in the demag-dominated limit.  The extrapolation perturbs
the right-hand side by $O(\Delta t^2)$; it therefore lowers the formal
order of the 5(4) pair for the demag contribution, and the embedded error
estimate cannot see it: both embedded solutions use the same extrapolated
field, so the extrapolation adds a local error of $O(\Delta t^3)$ per
step to the demag contribution that is absent from the embedded
difference, and the controller regulates only the remaining terms.
Empirically it is harmless: on SP4 (Tab.~\ref{tab:sp4}) the
extrapolated and the fully evaluated run differ by
$\max|\Delta\langle\mathbf{m}\rangle| = 1.1\times10^{-5}$ over the
\SI{1}{\nano\second} trajectory, the accepted-step count is within
2.8\,\% of mumax3's, and both agree with mumax3 (which starts from its
own, independently relaxed S-state) to $1.8\times10^{-2}$.
Lepadatu~\cite{lepadatu2022} recommends matching the extrapolation
order to the order of the integrator; at the tolerances used here the
linear variant already leaves trajectory and accepted-step count
essentially unchanged, so we have not pursued higher extrapolation
orders.  The problems of this paper probe the stability-limited regime
(Sec.~\ref{sec:results}), where the step size---and with it the
extrapolation error---is smallest; for accuracy-limited runs a cheap
a-posteriori safeguard is to compare the freshly computed field
$\mathbf{H}_n$ with its extrapolated prediction from the previous
step, which is available at no extra cost.

On the first step ($\mathbf{H}_{n-1}$ unavailable), we fall back
to a frozen field (slope${}=0$).  On rejected steps,
$\mathbf{H}_{n-1}$ is not updated, so the slope remains valid
for the retry.
The extrapolation state is a single stored field $\mathbf{H}_{n-1}$
($3N$ values), negligible against the six demag kernel arrays, and
Eq.~(\ref{eq:extrap}) is itself differentiable, so the scheme poses no
obstacle to automatic differentiation.

\subsubsection{Fused GPU integration}
\label{sec:fused}

A na\"ive Python implementation of adaptive time stepping incurs
a CPU--GPU synchronization at every step to check whether the
current time has reached the target.  With $\sim$30\,000 steps per
nanosecond at \SI{1}{\nano\meter} resolution, even \SI{0.3}{\milli\second}
of overhead per step adds \SI{9}{\second}---of the order of the entire
\SI{11.0}{\second} run of Tab.~\ref{tab:sp4}.

We eliminate this overhead by implementing the entire adaptive loop
inside \texttt{jax.lax.while\_loop}: the step attempt (seven RK stages,
error estimation, acceptance via \texttt{jnp.where}, and PI-controlled
step-size adaptation) executes as a single compiled XLA program that
runs without host round-trips.
An outer \texttt{jax.lax.scan} over target times collects the
spatially averaged magnetization trace.
The fused integrator matches the earlier monolithic implementation
within run-to-run noise while maintaining clean, modular code.

\subsection{Implicit integration (stiff problems)}
\label{sec:bdf}

For stiff problems --- strong exchange coupling, large damping,
hard/soft bilayers, quasistatic field protocols --- the explicit step
size is limited by stability far below the accuracy requirement, and an
implicit method pays off despite the nonlinear solve in every step.

\subsubsection{NDF/BDF with matrix-free Newton--GMRES}

\begin{figure}[htbp]
\centering
\resizebox{0.98\linewidth}{!}{%
\begin{tikzpicture}[font=\small,
    bx/.style={draw, rounded corners=3pt, align=center, minimum height=0.85cm, inner sep=5pt},
    nt/.style={font=\footnotesize, align=left, text width=4.3cm, anchor=west},
    ar/.style={->, thick, gray!70!black}]
  \node[bx, fill=gray!8, text width=3.9cm] (p) at (0,0) {predictor $\mathbf{m}^{(0)}$\\{\footnotesize from previous steps}};
  \node[bx, fill=red!8, text width=3.9cm] (r) at (0,-1.25) {residual $\mathbf{G}(\mathbf{m}^{(k)}) \approx \mathbf{0}$\,?};
  \node[bx, fill=green!14, text width=3.9cm] (l) at (0,-2.5) {solve\\ $(\mathbf{I} - c\,\mathbf{J})\,\delta\mathbf{m} = -\mathbf{G}$};
  \node[bx, fill=gray!8, text width=3.9cm] (u) at (0,-3.75) {$\mathbf{m}^{(k+1)} = \mathbf{m}^{(k)} + \delta\mathbf{m}$};
  \draw[ar] (p) -- (r); \draw[ar] (r) -- (l); \draw[ar] (l) -- (u);
  \draw[ar] (u.west) -- ++(-0.9,0) |- node[pos=0.25, left, font=\footnotesize, align=right]{not yet\\converged} (r.west);
  \draw[ar] (u.east) -- ++(0.5,0) node[right, font=\footnotesize]{converged $\to \mathbf{m}_{n+1}$};
  \node[nt] at (2.8,-1.25) {one full $\mathbf{f}$ $\Rightarrow$ \textbf{one stray field}};
  \node[nt] at (2.8,-2.55) {$\mathbf{J} = \partial\mathbf{f}/\partial\mathbf{m}$ is dense ($3N\times3N$):\\
     never formed --- GMRES needs only $\mathbf{J}\mathbf{v}$};
  \node[nt, text width=3.0cm, align=right, anchor=east] at (-3.6,-1.15) {${\approx}2$ Newton\\ iterations per time step};
\end{tikzpicture}}
\caption{{One implicit time step: Newton iteration on the nonlinear system
$\mathbf{G}(\mathbf{m}) \equiv \mathbf{m} - \sum_j a_j\,\mathbf{m}_{n+1-j}
- h\beta\,\mathbf{f}(\mathbf{m}) = \mathbf{0}$.  Newton stops when
$\|\mathbf{G}\|$ is small; the iteration itself is the standard
simplified-Newton arrangement of implicit micromagnetic solvers, as in
Ref.~\cite{suess2002}.  In the linear
solve the short-range Jacobian $\mathbf{P}$ replaces $\mathbf{J}$ as
the GMRES operator.}}
\label{fig:newton-step}
\end{figure}
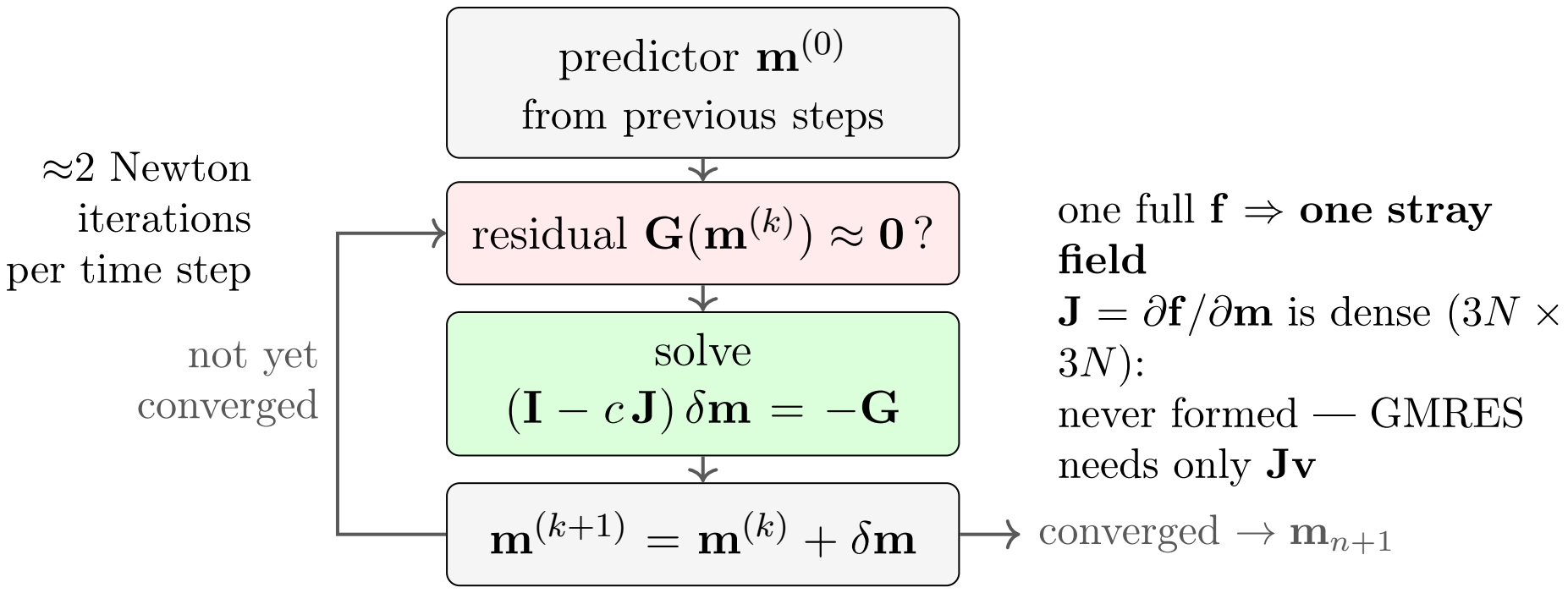

The implicit BDF method of order~$q$ approximates the solution at
$t_{n+1}$ by a polynomial extrapolation from the $q+1$~previous values,
then corrects this prediction by solving a nonlinear equation.
Specifically, the BDF formula requires
\begin{equation}
  \mathbf{m}_{n+1} = \sum_{j=1}^{q} a_j\,\mathbf{m}_{n+1-j}
  + h\,\beta\,\mathbf{f}(t_{n+1},\,\mathbf{m}_{n+1})\,,
  \label{eq:bdf}
\end{equation}
where $\mathbf{f} = \mathrm{d}\mathbf{m}/\mathrm{d}t$ is the LLG
right-hand side (including all effective-field contributions), $h$~is
the step size, and $a_j$, $\beta$ are the multistep coefficients, written $a_j$
to avoid a clash with the Gilbert damping $\alpha$.
The implementation uses the numerical differentiation formulas (NDF) of
Shampine and Reichelt~\cite{shampine1997}, a refinement of the BDF family
(the method behind MATLAB's \texttt{ode15s} and SciPy's \texttt{BDF}): each
BDF formula is augmented by the Klopfenstein--Shampine term
$\kappa_q\gamma_q(\mathbf{m}_{n+1}-\mathbf{m}^{(0)}_{n+1})$, which keeps the
order and A-stability of orders 1--2 but allows ${\approx}26\,\%$ larger
steps at equal accuracy ($\kappa_5=0$ recovers BDF5); we use it in Nordsieck
form with variable step and order, with the coefficients of
Ref.~\cite{shampine1997}.  All runs in this paper use orders 1--2.
Because $\mathbf{m}_{n+1}$ appears on both sides (implicitly through
$\mathbf{f}$), equation~(\ref{eq:bdf}) is a nonlinear system that is
solved by Newton iteration: starting from the predictor
$\mathbf{m}_{n+1}^{(0)}$, the polynomial extrapolation of the last $q+1$
solutions (the Nordsieck prediction),
each Newton step~$k$ computes a correction $\delta\mathbf{m}^{(k)}$
by solving the linear system
\begin{equation}
  \bigl(\mathbf{I} - c\,\mathbf{J}\bigr)\,\delta\mathbf{m}^{(k)}
  = -\mathbf{G}(\mathbf{m}^{(k)}),
  \qquad
  \mathbf{G}(\mathbf{m}) = \mathbf{m} - \sum_{j} a_j\,\mathbf{m}_{n+1-j}
  - c\,\mathbf{f}(\mathbf{m})\,,
  \label{eq:newton-bdf}
\end{equation}
where $c = h\,\beta$ is the multistep coefficient times the step size
and $\mathbf{J} = \partial\mathbf{f}/\partial\mathbf{m}$ is the Jacobian
of the LLG right-hand side.  Evaluating $-\mathbf{G}$ requires one
full evaluation of $\mathbf{f}$ (including the stray field);
the implementation evaluates it in the equivalent \texttt{ode15s}
form of Ref.~\cite{shampine1997}, which avoids re-forming the history
sum in every iteration.
Typically 2--3~Newton iterations suffice for convergence
(Fig.~\ref{fig:newton-step} summarizes one implicit step).

The key computational challenge is solving the linear
system~(\ref{eq:newton-bdf}).  Direct factorization of
$(\mathbf{I} - c\,\mathbf{J})$ is infeasible because $\mathbf{J}$
is a dense $3N\times 3N$ matrix (the stray-field Jacobian couples all
nodes).  Instead, we use iterative Krylov solvers
(GMRES~\cite{saadschultz1986}) in the matrix-free Newton--Krylov
tradition of stiff ODE solvers~\cite{brownhindmarsh1986,knollkeyes2004} that only
require matrix--vector products $\mathbf{J}\mathbf{v}$.

Following Suess~et~al.~\cite{suess2002}, we split the Jacobian as
$\mathbf{J} = \mathbf{J}_1 + \mathbf{L}\,\mathbf{J}_2$,
where $\mathbf{J}_1 = \partial\mathbf{f}/\partial\mathbf{m}
\big|_{\mathbf{H}}$ and $\mathbf{L} = \partial\mathbf{f}/
\partial\mathbf{H}\big|_{\mathbf{m}}$ are block-diagonal $3\times 3$
matrices from the LLG cross products (computed analytically from the
current~$\mathbf{m}$ and~$\mathbf{H}$), and
$\mathbf{J}_2 = \partial\mathbf{H}_\mathrm{eff}/\partial\mathbf{m}$
is the effective-field Jacobian.  The preconditioner
$\mathbf{P} = \mathbf{J}_1 + \mathbf{L}\,\mathbf{J}_2^{\mathrm{short}}$
retains only the short-range part of~$\mathbf{J}_2$---in the
implementation every local field term present in the model, i.e.\
exchange, anisotropy and DMI---discarding only the slowly varying
stray-field contribution.
The linear system~(\ref{eq:newton-bdf}) is then solved by one of two
strategies:

\paragraph{\texttt{gmres\_approx} (default)}
GMRES solves the \emph{approximate} Newton system
$(\mathbf{I} - c\,\mathbf{P})\,\delta\mathbf{m} = \mathbf{b}$,
using the short-range Jacobian $\mathbf{P}$ of the Suess-2002
splitting~\cite{suess2002} as the \emph{operator} rather than as a
preconditioner for the full Jacobian.  The stray-field
Jacobian is excluded entirely from the linear solve; the stray
field enters only through the Newton right-hand side
$\mathbf{b} = -\mathbf{G}(\mathbf{m}^{(k)})$,
which requires one full RHS evaluation (including
$\mathbf{H}_\mathrm{demag}$) per Newton iteration ($\sim$2 per step).
This is the decisive difference from the scheme of Suess~et~al.~\cite{suess2002}:
there the sparse operator $\mathbf{P}$ (assembled, stray field omitted) was the
right preconditioner of CVODE's GMRES on the exact system
$(\mathbf{I}-h\beta\mathbf{J})\,\delta\mathbf{m} = \mathbf{r}$; every
Krylov iteration cost one sparse solve $\mathbf{P}\mathbf{w}=\mathbf{x}$
(BiCG with RILU) \emph{and} one product
$(\mathbf{I}-h\beta\mathbf{J})\,\mathbf{w}$ formed by a finite
difference of the full right-hand side --- one hybrid FE/BE stray-field
evaluation per Krylov iteration.  Using $\mathbf{P}$ as the
operator removes the stray field from the Krylov loop altogether (it
appears only in the $\sim$2 residuals per step), removes the inner solve,
and lets the whole GMRES run on the GPU inside one compiled program
without any assembled matrix.  The exact-Jacobian row of Tab.~\ref{tab:sp4} reproduces the 2002
arrangement with the same code and quantifies the price: $23\times$ on
the FE SP4 problem.
The GMRES loop is JIT-compiled via \texttt{jax.lax.while\_loop} into the
same program, eliminating Python dispatch overhead.
Because the operator $(\mathbf{I} - c\,\mathbf{P})$ involves only
the exchange/anisotropy/DMI operator (stencil on FD, sparse matvec on FE) and LLG cross products, a GMRES iteration involves no
stray-field evaluation; it costs ${\approx}0.19$\,ms (FD, fused) and 0.34\,ms
(FE, hybrid; solver variants of Tab.~\ref{tab:sp4}) at the 1\,nm problem size (run time divided by the Krylov counts
of Tab.~\ref{tab:sp4}, an upper bound that includes the Newton residuals; the
lean variants with host-side step logic give 0.92 and 0.45\,ms).
The operator itself costs about one cheap RK stage (${\approx}0.03$\,ms); the
remainder is the Krylov bookkeeping (Gram--Schmidt against the stored basis).

\paragraph{\texttt{fgmres\_exact}}
Flexible GMRES (FGMRES)~\cite{saad1993} solves the \emph{exact}
system $(\mathbf{I} - c\,\mathbf{J})\,\delta\mathbf{m} = \mathbf{b}$,
where $\mathbf{J}$ includes the full stray-field Jacobian---the
arrangement of Suess~et~al.~\cite{suess2002}, with the short-range Jacobian as the
preconditioner.  Each
outer FGMRES iteration requires one Jacobian--vector product
$\mathbf{J}\mathbf{v}$, computed exactly by forward-mode automatic
differentiation of the complete right-hand side (a linear
\texttt{custom\_jvp} rule reduces it to one effective-field evaluation
of $\mathbf{v}$, including the demag operator)---one stray-field
evaluation per Krylov iteration.  The short-range Jacobian
$(\mathbf{I} - c\,\mathbf{P})^{-1}$ serves as an inner
preconditioner, applied by $\sim$5 inner GMRES iterations.  This
approach is more accurate per Newton step but $23\times$ slower on the
1\,nm FE problem (\SI{868}{} vs \SI{37.8}{\second}, Tab.~\ref{tab:sp4}),
because the number of stray-field evaluations per step equals the number of
outer Krylov iterations (${\approx}35$ per step at 1\,nm).

\paragraph{Impact on step count}
Because the BDF error controller operates on the ODE truncation
error (not the Newton residual), both strategies produce the same
number of accepted time steps---provided Newton converges in both
cases.  At 1\,nm this holds in practice: the exact-Jacobian run accepts
1\,081 steps against 1\,125 for the short-range operator --- at $23\times$ the
wall time, since every Krylov iteration costs one FMM evaluation.
The \texttt{gmres\_approx} strategy remains the method of choice: its
linear solves are capped at 50 iterations (46--49 per Newton solve on average; the
relative residual 0.05 is rarely reached at 1\,nm, i.e.\ Newton is inexact
by construction), and Newton converges in two iterations on 1\,115 of
1\,119 steps; the 65 (FD) and 80 (FE) attempts that fail the Newton test
are retried with a smaller step.

\paragraph{Block-Jacobi preconditioning of the short-range operator}
The short-range system $(\mathbf{I}-c\,\mathbf{P})$ can in turn be
right-preconditioned at almost no cost by
$\mathbf{M} = \mathrm{blockdiag}_i\,[\,\mathbf{I} -
c\,(\mathbf{J}_{1,i} + \mathbf{L}_i\,\mathbf{B}_i)\,]$,
where $\mathbf{B}_i$ is the \emph{exact} $3\times3$ diagonal block of
$\mathbf{J}_2^{\mathrm{short}}$ at node~$i$.  The blocks are extracted
matrix-free by graph coloring: nodes of equal color do not interact
through the nearest-neighbour operator, so applying
$\mathbf{J}_2^{\mathrm{short}}$ to color-masked unit vectors returns
the blocks exactly --- $2\times3=6$ Jacobian--vector products on the FD
grid (checkerboard coloring), $(5\text{--}8)\times3$ on the FE mesh
(greedy coloring of the element graph).  Because
$\mathbf{J}_2^{\mathrm{short}}$ is constant for quadratic energies, the
extraction is performed once; the analytic cross-product factors
$\mathbf{J}_{1,i}$, $\mathbf{L}_i$ are refreshed whenever the
preconditioner is rebuilt.  Applying $\mathbf{M}^{-1}$ costs one batched
$3\times3$ solve per node and Krylov iteration.

Whether this pays off depends on the Krylov load.
On SP4 at \SI{1}{nm}, where the exchange
stiffness drives 91--99 GMRES iterations per step, the block-Jacobi
halves the iteration count (46 per step) and reduces the integration
time from 19.6 to \SI{11.5}{s} (FD, fused, $1.70\times$) and from 37.8 to
\SI{20.9}{s} (FE, hybrid, $1.81\times$; Tab.~\ref{tab:sp4}) --- bringing the implicit
solver level with the extrapolated explicit integrator on the FD
problem (11.5 vs.\ \SI{11.0}{s}) and $2.6\times$ ahead of it on FE
(20.9 vs.\ \SI{54.8}{s}; Tab.~\ref{tab:sp4}).
On the bilayer of
Sec.~\ref{sec:spring}, which needs only ${\approx}9$ GMRES iterations per
Newton solve, the per-iteration overhead makes the preconditioned runs 13--30\%
\emph{slower} (Tab.~\ref{tab:exchange_spring}).  The solver therefore decides at run time (the default):
an exponential moving average of the GMRES iterations per Newton solve
enables the preconditioner once it stays above
$\min(25,\,0.75\,n_{\max})$ for ten consecutive solves and disables it
when it drops below~6.  These thresholds are fixed heuristics---roughly
half the GMRES iteration cap, with hysteresis against rapid
switching---and are used unchanged for every problem in this paper.  The adaptive runs come within 12\% of the
enforced preconditioner on SP4 (12.8 and \SI{23.0}{s}; the gap is the
one-time compilation of
the preconditioned step kernel at the switch) and match the
unpreconditioned solver on the bilayer to within run-to-run spread
(11.0 and \SI{112.3}{s}).  The quasistatic hysteresis sweep of
Sec.~\ref{sec:spring} is the exception: every field segment restarts
from a quiet state, so the sustain window re-engages the preconditioner
only after the stiff part of each segment has passed; there the
preconditioner is enforced (Tab.~\ref{tab:hyst}).

\subsection{Choosing an integrator}

The rule of thumb follows from the two regimes: while the step size is
set by accuracy, the explicit integrator of Sec.~\ref{sec:explicit} is
the fastest choice on both backends; once stability caps the step, the
implicit solver of Sec.~\ref{sec:bdf} wins by 27--124$\times$ in step
count and up to $19\times$ in wall time; with block-Jacobi
preconditioning up to $268\times$ and $32\times$
(Sec.~\ref{sec:spring}).  Both
are selected by the \texttt{method} argument of the same
\texttt{jm.llg} call.

\section{Unified interface}
\label{sec:interface}

Both backends expose the same factory API, deliberately close to the
field-object interfaces of magnum.np~\cite{magnumnp} and
NeuralMag~\cite{neuralmag}; all optimizations of
Sec.~\ref{sec:timeint} live below this level, invisible to the user.
A complete simulation is a handful of lines:

\begin{lstlisting}
import jaxmag as jm

# the mesh line picks the backend:
#   jm.fd (FFT demag)  or  jm.fe (FMM demag)
mesh  = jm.fd.make_mesh(lx=500e-9, ly=125e-9,
                        lz=3e-9, dx=1e-9)
exch  = jm.make_exchange(mesh, A=1.3e-11, Ms=8e5)
demag = jm.make_demag(mesh, Ms=8e5)

m0  = jm.relax(jm.init_m(mesh, (1, 1, 0)),
               [exch, demag])
sol = jm.llg(m0, [exch, demag], H_ext=H_ext,
             alpha=0.02, t_span=(0.0, 1e-9),
             t_eval=t_eval, method="dopri5")
sol.t, sol.m   # averaged magnetization trace
\end{lstlisting}

Fields are plain callables $f(\mathbf{m}) \mapsto \mathbf{H}$; the one
flagged as expensive (demag) is evaluated once per step and
extrapolated across the Runge--Kutta stages
(Sec.~\ref{sec:extrap}), and its FFT/FMM kernel buffers are threaded
through the integration loop as runtime arguments rather than being
captured as compile-time constants.  The generic integrator itself
lives in the separate \texttt{jax-ode} package and follows the
SciPy convention
(\texttt{solve\_ivp(rhs, t\_span, y0, rhs\_expensive=..., args=...)});
\texttt{jm.llg} is a thin wrapper that assembles the split right-hand
side from the field objects.
Only the mesh factory is backend-specific; \texttt{make\_exchange},
\texttt{make\_demag}, \texttt{relax} and \texttt{llg} are shared, so switching
between FD and FE changes a single line.  On the FE side
\texttt{make\_mesh} also imports tetrahedral meshes of arbitrary
geometry from Gmsh files, so the box constructor shown above is merely
the simplest case.  This enables direct comparison of
both discretizations on the same physical problem.

\section{Results}
\label{sec:results}

\subsection{$\mu$MAG Standard Problem 4}

We validate \texttt{jaxmag} on the $\mu$MAG Standard Problem~4~\cite{mumag_sp4}:
a $500 \times 125 \times \SI{3}{\nano\meter}$ Permalloy thin film
($M_\mathrm{s} = \SI{8e5}{\ampere\per\meter}$, $A = \SI{1.3e-11}{\joule\per\meter}$,
$\alpha = 0.02$) subjected to Field~1
($\mathbf{B} = (-24.6, +4.3, 0)\,\si{\milli\tesla}$) after relaxation
to the S-state.  Both \texttt{jaxmag} and mumax3 use the same
$500 \times 125 \times 3$ grid with \SI{1}{\nano\meter} cells
(187\,500 cells), and start from independently relaxed S-states.

Table~\ref{tab:sp4} compares integration times on a single B200-183\,GB
(MUSICA cluster of the Austrian Scientific Computing infrastructure,
ASC; \ref{app:hardware}).  All times follow the
measurement protocol of this paper: \emph{run} is the pure integration
wall time (best of three warm runs for the explicit integrators), while
\emph{setup} collects everything that happens once---demag kernel or
FMM tree construction and JIT compilation---and is reported separately.
For mumax3 the run
time is the file-timestamp difference of two one-cell markers written
immediately before and after \texttt{run(1e-9)}; its kernel build
(\SI{0.7}{\second}) and its own S-state relaxation (\SI{28.8}{\second})
are measured separately and excluded, as are ours.

\subsubsection{FD backend}
With demag extrapolation, fused GPU integration, and kernel
passing (Sec.~\ref{sec:interface}), the FD backend integrates SP4 in \SI{11.0}{\second}, i.e.\
$2.5\times$ faster than mumax3~3.12 with the same \SI{1}{\nano\meter}
grid (on an H100 the same pair gives \SI{13.1}{} vs \SI{36.4}{\second},
$2.8\times$); without extrapolation (seven fresh FFT evaluations per
attempted step) the run time increases $3.1\times$ to \SI{33.6}{\second}.
The step counts differ by 2.8\,\%, so the gain comes from the cost per
step (0.35 vs 0.93\,ms): \texttt{jaxmag} evaluates the stray field
${\approx}6\times$ less often than mumax3 (31\,253 vs
$\approx$181\,500).  Per right-hand side the two codes are at par
(${\approx}0.16$ vs 0.16\,ms); from the two \texttt{jaxmag} runs one
in-loop stray-field evaluation costs 0.12\,ms and the seven cheap stages
with the step controller 0.23\,ms per step, i.e.\ 65\,\% of the step,
which is why the speed-up is $2.5\times$ rather than $6\times$.
The error controllers of the two codes differ (\texttt{jaxmag}: a mixed
relative--absolute per-component test; mumax3: an absolute
\texttt{MaxErr} bound on the per-cell error vector), so the comparison
was repeated at matched tolerance settings on the same H100: neither
code's step count changes by more than 0.2\,\% across one to two orders of
magnitude in tolerance, because the \SI{1}{\nano\meter} exchange
stiffness limits the stable explicit step to
${\approx}\SI{33}{\femto\second}$; the speedup is cost per step, not a
tolerance effect.
Kernel passing---where the demag convolution kernels are passed as
JIT function arguments rather than captured as XLA compile-time
constants---reduces compile time and improves runtime by
$\sim$20\%, while also enabling simulations at arbitrarily large~$N$
without host memory overflow.

Table~\ref{tab:sp4} also lists the implicit-BDF variants of
Sec.~\ref{sec:bdf}, with the nonlinear and linear iteration counts
that the matrix-free solver needs.  On the FD backend, SP4 takes 1\,119
BDF steps (1\,184 attempts; 65 Newton convergence failures, no error-test
failures); each step needs 2.0 Newton iterations and 92 GMRES
iterations in total, i.e.\ 46 Krylov vectors per Newton solve, and each
Newton iteration costs 1.1 right-hand-side evaluations---so the whole
run evaluates the stray field 2\,459 times, 13$\times$ less often than
the explicit integrator, but the Krylov work (92 preconditioned
matrix-vector products per step) makes it the slower choice for this
non-stiff problem even with the fused step kernel (\SI{19.6}{} vs
\SI{11.0}{\second} on the B200; the lean solver with host-side step
logic takes \SI{95.1}{\second}).

\subsubsection{FE backend}
On the FE backend, where each stray-field evaluation is an
FMM traversal, \texttt{gmres\_approx} BDF needs only $\sim$2 FMM
calls per step and overtakes the explicit integrator even for SP4:
\SI{37.8}{} vs \SI{54.8}{\second} pure run time, with 2.0 Newton and 99
GMRES iterations per step and 2\,508 FMM calls in total against 35\,489 for the
explicit integrator (jaxFMM~0.8, B200; Tab.~\ref{tab:sp4}); without extrapolation
the explicit FE run takes \SI{120.3}{\second} (248\,325 FMM calls), so the
extrapolation gains $2.2\times$ on this backend.  Replacing the
short-range operator by exact automatic-differentiation Jacobian-vector
products --- the 2002 arrangement, one FMM per Krylov iteration --- costs
\SI{868}{\second}, a factor 23.
The FE trajectory agrees with mumax3 to $5.6\times10^{-2}$ and with the
FD run to $5.0\times10^{-2}$ (different discretization and S-state);
its extrapolated and fully evaluated versions agree to
$5.9\times10^{-6}$.

\begin{table}[htbp]
\centering
\caption{SP4 solver comparison ($500\times125\times\SI{3}{\nano\meter}$,
$\Delta x = \SI{1}{\nano\meter}$, \SI{1}{\nano\second} dynamics), a
single NVIDIA B200 GPU (\SI{183}{GB}; MUSICA ASC).
FD: \num{187500} cells (FFT demag).
FE: 252\,504 nodes, \num{1125000} tets (FMM demag).
\emph{Run} = pure integration wall time (best of three warm runs for
the explicit integrators); \emph{setup} = demag kernel / FMM tree
construction plus JIT compilation, incurred once.
\emph{Steps} = accepted steps; \emph{RHS} = evaluations of the nonlinear
right-hand side $\mathbf{f}(\mathbf{m})$ (Dopri5: 7 stages per attempted
step, no FSAL reuse; BDF: one per Newton residual); \emph{stray} = total
stray-field (FFT or FMM) evaluations, including applications of the demag
operator to Krylov vectors (Dopri5+extrap: one per attempted step; BDF
gmres\_approx: one per Newton residual, none inside GMRES; exact
$\vec J\vec v$: additionally one per Krylov iteration, note~$^c$).
\emph{Newton} and \emph{GMRES} = nonlinear and linear iterations per
accepted step.
rtol = atol = $10^{-4}$ (step counts are stability-, not
tolerance-limited at this resolution: see text).
\texttt{float32} state, \texttt{float64} Newell kernel build;
MF = short-range Jacobian~\cite{suess2002} as Newton operator (the Newton
matrix is never assembled); BJ = block-Jacobi preconditioner of the
short-range system.}
\label{tab:sp4}
{\scriptsize\setlength{\tabcolsep}{3pt}
\begin{tabular}{@{}llrrrrrrr@{}}
\toprule
Method & Prec. & Run & Setup & Steps & Newton & GMRES & RHS & Stray \\
 & & [s] & [s] & & /step & /step & evals & evals \\
\midrule
\multicolumn{9}{@{}l}{\textit{FD (FFT, \num{187500} cells, $\Delta x{=}1$\,nm)}} \\
Dopri5 no extrap      & ---  & 33.6 & 21 & 30\,584 & --- & --- & 214\,487 & 214\,487 \\
mumax3 (MaxErr $10^{-5}$)& ---  & 28.1 & 0.69$^a$ & 30\,257 & --- & --- & $\approx$181.5k$^b$ & $\approx$181.5k$^b$ \\
Dopri5 + extrap       & ---  & \textbf{11.0} & 20 & 31\,088 & --- & --- & 218\,771 & 31\,253 \\
BDF gmres\_approx, lean & MF & 95.1 & 21 & 1\,119 & 2.0 & 91.8 & 2\,459 & 2\,459 \\
BDF gmres\_approx, fused & MF & 19.6 & 21 & 1\,117 & 2.0 & 91.3 & 2\,441 & 2\,441 \\
BDF fused + block-Jacobi & MF{+}BJ & 11.5 & 21 & 1\,080 & 2.0 & 45.6 & 2\,208 & 2\,208 \\
BDF fgmres, exact $\vec J\vec v$ (AD) & MF (inner) & 639.1 & 26 & 1\,079 & 2.0 & 30.8 & 2\,184 & 35\,468$^c$ \\
BDF no prec., exact $\vec J\vec v$ & --- & 3\,928 & 31 & 1\,113 & 2.2 & 90.2 & 2\,414 & 102\,752$^c$ \\
\midrule
\multicolumn{9}{@{}l}{\textit{FE (FMM, 252\,504 nodes, jaxFMM 0.8)}} \\
Dopri5 no extrap      & ---  & 120.3 & 23 & 35\,146 & --- & --- & 248\,325 & 248\,325 \\
Dopri5 + extrap       & ---  & 54.8 & 20 & 35\,147 & --- & --- & 248\,423 & 35\,489 \\
BDF gmres\_approx, lean   & MF & 50.8 & 33 & 1\,125 & 2.0 & 99.2 & 2\,507 & 2\,507 \\
BDF gmres\_approx, hybrid & MF & 37.8 & 103 & 1\,125 & 2.0 & 99.3 & 2\,508 & 2\,508 \\
BDF hybrid + block-Jacobi & MF{+}BJ & \textbf{20.9} & 30 & 1\,081 & 2.0 & 46.4 & 2\,210 & 2\,210 \\
BDF fgmres, exact $\vec J\vec v$ (AD) & MF (inner) & 868.0 & 45 & 1\,081 & 2.0 & 35.1 & 2\,198 & 40\,141$^c$ \\
BDF no prec.          & ---  & 4\,334 & 51 & 1\,124 & 2.0 & 99.1 & 2\,494 & 113\,882$^c$ \\
\bottomrule
\multicolumn{9}{@{}p{0.97\linewidth}}{\scriptsize
  $^a$Demag kernel only; mumax3's own S-state relaxation (\SI{28.8}{s})
  is excluded, as is ours.
  $^b$Six torque evaluations per RK45 step (FSAL); rejected steps are
  not reported.
  $^c$With the exact Newton operator every Krylov iteration applies the
  (linear) demag operator to the Krylov vector, so stray = RHS + GMRES
  iterations; the forward-mode \texttt{jax.jvp} also re-evaluates the
  unchanged primal alongside each tangent, and the measured run times
  include this.
  \emph{Hybrid} runs the BDF step logic in three fused GPU kernels,
  \emph{lean} keeps it on the host; the fused FD solver (one
  \texttt{lax.while\_loop} step kernel) removes the host-side step logic
  that dominates the lean FD run.} \\
\end{tabular}
}
\end{table}

\subsection{Magnetization dynamics comparison}

\begin{figure}[htbp]
\centering
\includegraphics[width=\textwidth]{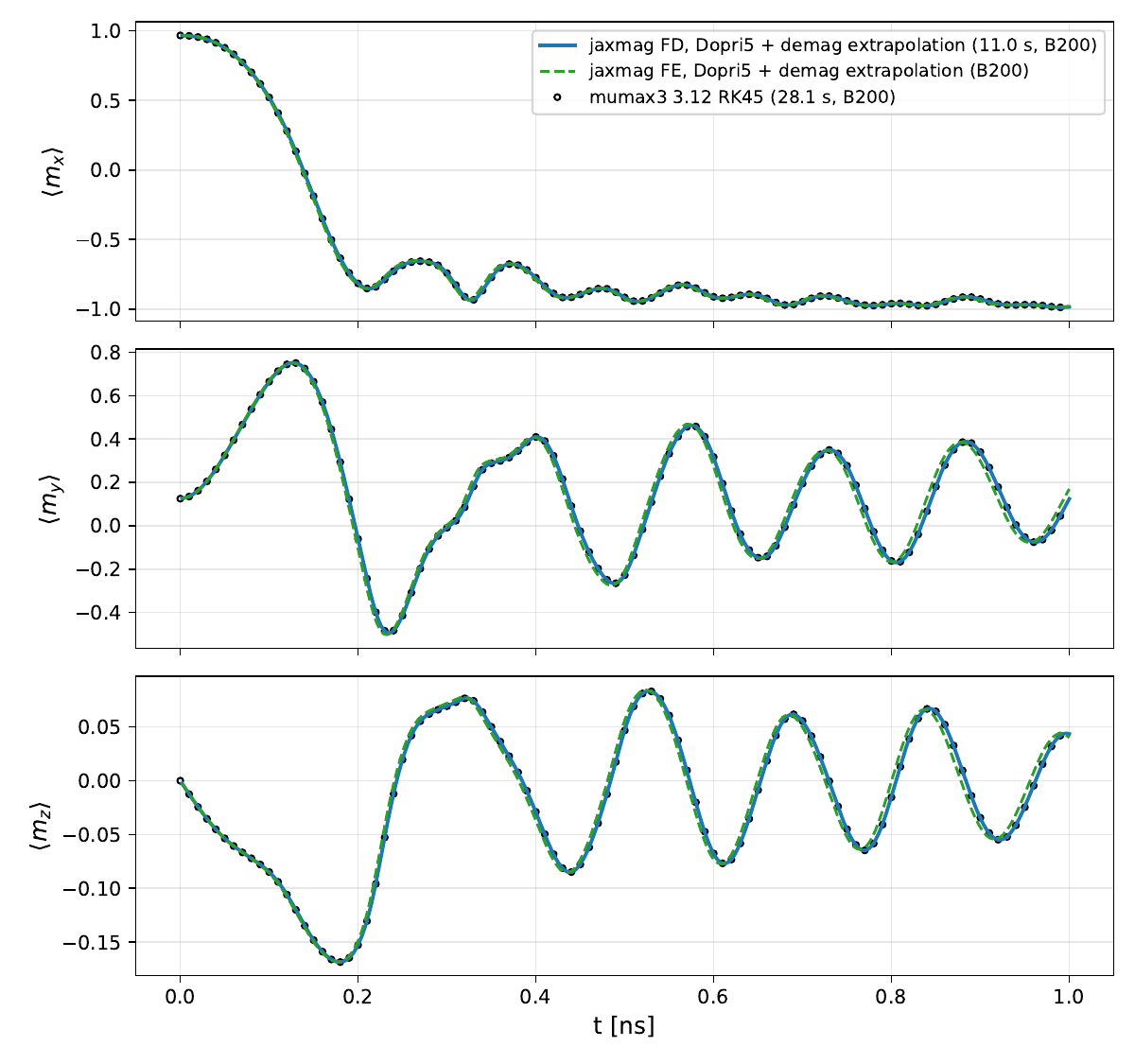}
\caption{SP4 Field~1 dynamics at $\Delta x = \SI{1}{\nano\meter}$:
\texttt{jaxmag} FD ($500 \times 125 \times 3$, \num{187500} cells) and
FE ($\sim$252\,k nodes), both Dopri5 with demag extrapolation, vs
mumax3~3.12 RK45 (circles, every fifth table row), all on the same B200
(run times in Tab.~\ref{tab:sp4}).}
\label{fig:sp4_1nm_fe}
\end{figure}

Figure~\ref{fig:sp4_1nm_fe} shows the spatially averaged magnetization
of the FD and FE backends at \SI{1}{\nano\meter} resolution from the
runs of Tab.~\ref{tab:sp4}, together with mumax3; all three agree
within line width
(the quantitative agreement was given in Sec.~\ref{sec:extrap}).
For long coherent spin-wave propagation the $O(\Delta t^2)$ stage
extrapolation would manifest itself primarily as a slowly accumulating
phase error; such studies should validate against a non-extrapolated
reference run (a single switch) or use the a-posteriori comparison
described in Sec.~\ref{sec:extrap}.

\begin{figure}[htbp]
  \centering
  \includegraphics[width=\linewidth]{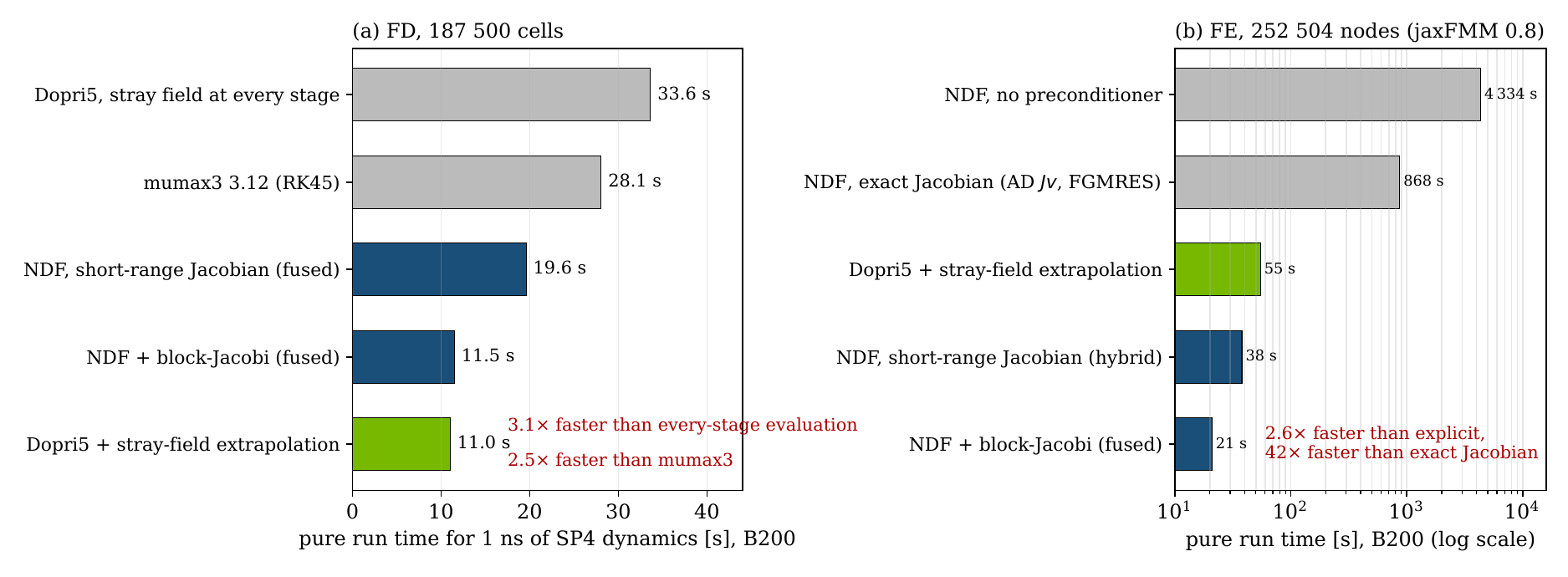}
  \caption{What the two integrators buy on $\mu$MAG Standard Problem~4 at
    $\Delta x = \SI{1}{\nano\meter}$ (\SI{1}{\nano\second} of dynamics, pure run
    time, setup excluded; MUSICA B200; all numbers from
    Tab.~\ref{tab:sp4}).  (a)~FD backend, \num{187500} cells: evaluating the
    stray field once per attempted step and extrapolating it across the
    stages makes the explicit integrator $3.1\times$ faster than evaluating it
    at every stage and $2.5\times$ faster than mumax3~3.12 at step counts
    within 3\,\%; with block-Jacobi preconditioning the fused implicit NDF
    solver draws level (11.5 vs.\ \SI{11.0}{s}).
    (b)~FE backend, 252\,504 nodes
    (jaxFMM~0.8): the implicit NDF integrator with the
    short-range Jacobian~\cite{suess2002} as Newton operator needs 2\,508 FMM
    calls instead of 35\,489; with block-Jacobi preconditioning it is
    $2.6\times$ faster than the explicit
    integrator and $42\times$ faster than the exact-Jacobian (2002)
    arrangement (Tab.~\ref{tab:sp4}).}
  \label{fig:gains}
\end{figure}

Figure~\ref{fig:gains} summarizes the gains of the two integrators on this
problem.

\subsection{Multi-GPU scaling}

The FD backend scales across multiple GPUs via sharded FFT.
Table~\ref{tab:scaling} shows results for large problems on
NVLink-connected GPU clusters.

\begin{table}[htbp]
\centering
\caption{Multi-GPU scaling for LLG dynamics with demag extrapolation.
Permalloy cube, $N = 600^3$ (216\,M cells, $\Delta x = \SI{7}{nm}$,
\SI{4.2}{\micro\meter} edge), \SI{1}{ns} of dynamics, $\alpha=1$,
$\mathbf{m}_0 = (0.02, 0, 1)/|\cdot|$, no thermal noise;
one MUSICA node with 8$\times$ NVIDIA B200 GPUs (NVLink).
\emph{Run} = timed second run (JIT warm; mumax3: marker timestamps of one run); \emph{setup} = Newell kernel build + mesh
(\texttt{jaxmag}) or kernel build (mumax3), reported separately.
}
\label{tab:scaling}
{\scriptsize
\begin{tabular}{@{}rlrrrrrr@{}}
\toprule
GPUs & Code & Run [s] & Setup [s] & Steps & RHS & Stray & Speedup \\
\midrule
  $4\times$ B200 & \texttt{jaxmag} (extrap) & \SI{22.3}{} & 174 & 325 & 2\,338 & 334 & $14.7\times$ \\
  $8\times$ B200 & \texttt{jaxmag} (extrap) & \SI{12.2}{} & 179 & 325 & 2\,317 & 331 & $27\times$ \\
  $8\times$ B200 & \texttt{jaxmag}, NDF short-range $\mathbf{P}$$^{\dagger}$ & \SI{5174}{} & 176 & 332 & 753 & 753 & $0.06\times$ \\
  $1\times$ B200 & mumax3 3.12 & \SI{329}{} & 62 & 342 & $\approx$2\,052 & $\approx$2\,052 & $1.0\times$ \\
\bottomrule
\multicolumn{8}{@{}p{0.97\linewidth}}{\footnotesize
  \emph{RHS} and \emph{Stray} count as in Tab.~\ref{tab:sp4}
  (attempts = steps + rejections).
  \emph{Speedup} = mumax3 run time (\SI{329}{\second}, one GPU) divided
  by the row's run time.
  $^{\dagger}$implicit reference run, \emph{lean} solver variant (see
  text; the fused step kernels of Tab.~\ref{tab:sp4} are single-GPU).
  mumax3 does not report evaluation counts: ${\approx}6$ torque
  evaluations per RK45 step (FSAL), each with one stray field.
  Per step: 68.7 / 37.6\,ms (4 / 8 GPUs) vs.\ 962\,ms (mumax3).
  All \texttt{jaxmag} variants give the same trajectory to
  $2\times10^{-5}$.} \\
\end{tabular}
}
\end{table}

\begin{figure}[htbp]
\centering
\includegraphics[width=\textwidth]{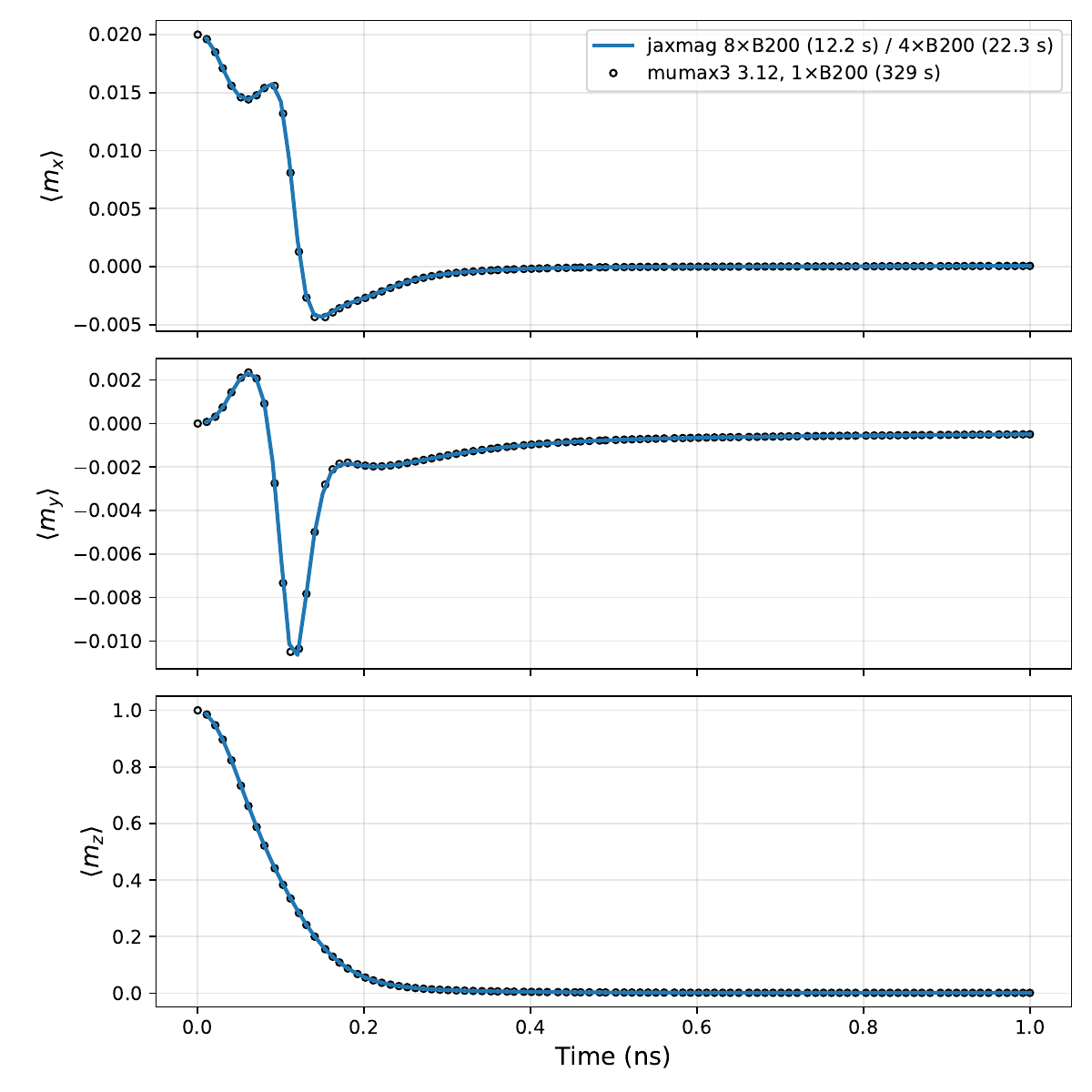}
\caption{$N=600$ cube (216\,M cells, $\Delta x = 7\,$nm, $\alpha=1$):
\texttt{jaxmag} FD with demag extrapolation on $8\times$ B200
(\SI{12.2}{\second}; the $4\times$ B200 run, \SI{22.3}{\second}, gives the
same trace to $2\times10^{-5}$) vs mumax3~3.12 on $1\times$ B200 of the same node
(\SI{329}{\second}, circles).  Same initial state, no thermal noise; the
traces agree to $\max|\Delta\langle\mathbf{m}\rangle| = 1.2\times 10^{-3}$.
}
\label{fig:cube600}
\end{figure}

Figure~\ref{fig:cube600} shows the spatially averaged magnetization
for the $N=600$ cube.  Both codes start from the identical initial
state $\mathbf{m}_0 = (0.02, 0, 1)/|\cdot|$ (no thermal noise) and
agree to $\max|\Delta\langle\mathbf{m}\rangle| = 1.2\times10^{-3}$ throughout the
\SI{1}{\nano\second} transient.  The final magnetization
($\langle m_z\rangle \approx 0.001$) confirms that the cube has
relaxed into a flux-closed multi-domain configuration (Permalloy, no
anisotropy term).  At $\Delta x = \SI{7}{nm}$ the cells exceed the
Permalloy exchange length (${\approx}\SI{5.7}{nm}$), so this run is a
performance benchmark, not a converged physical prediction.

For a direct comparison at $N=600$ (216 million cells), \texttt{jaxmag}
on $8\times$~B200 integrates \SI{1}{\nano\second} of LLG dynamics in
\SI{12.2}{\second} (\SI{22.3}{\second} on four GPUs), compared to
\SI{329}{\second} for mumax3~3.12 on a single B200 of the same
node---a $27\times$ ($15\times$) speedup, with both codes agreeing to
$\max|\Delta\langle\mathbf{m}\rangle| = 1.2\times10^{-3}$ over the
transient.  The step counts are again close (325 vs 342), so the
speedup combines the ${\approx}6\times$ fewer stray-field evaluations
with the multi-GPU FFT (a single-GPU \texttt{jaxmag} reference at this
size was not measured, so the two factors are not separated here).  The slab transpose is the single NCCL all-to-all
of \texttt{jax.lax.all\_to\_all}.
A reference run of the implicit solver puts the choice of integrator for
this problem class in perspective: on the same eight B200, NDF with
host-side step logic (lean) integrates
the identical nanosecond in \SI{5174}{\second} (332 steps, 669 Newton and
2\,646 GMRES iterations on the short-range operator, 32 convergence
failures; the stray field enters only through the Newton
residuals)---$424\times$ slower
than the extrapolated Dopri5 run.  For large FD problems at moderate
stiffness the extrapolated explicit integrator is clearly the method of
choice; the implicit path pays off in the stiff finite-element setting of
Tab.~\ref{tab:sp4}.
The same configuration extends to $10^9$ cells: a $7\,\mu$m Permalloy
cube ($1000^3$, $\Delta x = \SI{7}{nm}$) integrates \SI{1}{ns} of LLG dynamics
on the eight B200 in \SI{80}{\second} at $\alpha = 1$ (406 steps)
and \SI{245}{\second} at $\alpha = 0.1$ (1\,795 steps); the fp64 Newell kernel build for this grid (\SI{15}{\minute},
or \SI{5}{\minute} from the on-disk kernel cache) is incurred once.

\subsection{Bilayer exchange spring}
\label{sec:spring}

As a further validation, we compute the switching field
$B_\mathrm{sw}$ of a hard/soft bilayer exchange spring.
With $\alpha = 1$ (pure damping, no demag), the analytical
Kronm\"uller~\cite{kronmueller2003} result is $B_\mathrm{sw} = \SI{1568}{\milli\tesla}$.
Our FD implementation yields $B_\mathrm{sw} = \SI{1580.8}{\milli\tesla}$,
in excellent agreement with mumax3 (\SI{1581}{\milli\tesla}) and
magnum.pi (\SI{1585}{\milli\tesla}).

Table~\ref{tab:exchange_spring} compares the three solvers on the full
three-dimensional bilayer (FD, \SI{1}{nm} cells, $\alpha = 1$, full stray
field): a field step to $B = \SI{-1.66}{T} \approx 1.05\,B_\mathrm{sw}$ at
$t = 0$ switches the stack within \SI{0.25}{ns}, integrated for \SI{5}{ns}.
The problem is stiff: mumax3 and our explicit integrator both sit at the
stability limit ($\approx$\,58\,000 steps, unchanged at ten times looser
tolerance), while the implicit NDF needs 27--48$\times$ fewer steps and, with
the fused step kernel, wins in wall time at both sizes --- $16\times$
($10^6$ cells) and $19\times$ ($10^7$) over mumax3.

The advantage compounds over long protocols
(Tab.~\ref{tab:hyst}): sweeping the same bilayer from
$+2$ to \SI{-2}{T} in \SI{1.01}{\micro s} (a quasistatic staircase
hysteresis loop, 81 field segments of \SI{12.5}{ns}), the
explicit codes stay pinned at the \SI{87}{fs} stability limit
($\approx$\,143\,000 steps per field segment), whereas the implicit solver
needs $\approx$\,1\,150 --- $124\times$ fewer steps --- and completes the
sweep in \SI{0.75}{h} against \SI{4.9}{h} for our explicit run and
\SI{10.0}{h} for mumax3, with the same loop.  Unlike the \SI{5}{ns}
switching, the quasistatic sweep carries a heavy Krylov load (31 GMRES
iterations per Newton solve, against ${\approx}9$ for the switching
run), so the block-Jacobi preconditioner of
Sec.~\ref{sec:bdf} pays off twice --- it halves the Krylov load
\emph{and} the step count, the latter because the more accurate linear
solves reduce the Newton convergence failures and the step-size cuts
they trigger --- and brings the sweep to \SI{0.31}{h}:
$2.4\times$ ahead of the unpreconditioned implicit solver and
$32\times$ ahead of mumax3.

\begin{table}[htbp]
\centering
\caption{{Hard/soft bilayer switching (FD, $\Delta x = \SI{1}{nm}$,
$\alpha = 1$, full stray field, field step $B=\SI{-1.66}{T}$ at $t=0$,
\SI{5}{ns}), one MUSICA B200; pure integration time.
Hard layer ($z<0$): $K_1 = \SI{1}{MJ/m^3}$, saturation polarization
$J_\mathrm{s} = \mu_0 M_\mathrm{s} = \SI{1}{T}$,
$A = \SI{1e-11}{J/m}$; soft layer ($z \ge 0$): $K_1 = \SI{0.1}{MJ/m^3}$,
$J_\mathrm{s} = \SI{0.25}{T}$, $A = \SI{0.25e-11}{J/m}$; easy axis along $z$.
Grids: $128\times128\times64$ ($10^6$ cells, \SI{32}{nm} per layer) and
$280\times280\times128$ ($10^7$ cells, \SI{64}{nm} per layer).}}
\label{tab:exchange_spring}
{\footnotesize
\begin{tabular}{@{}lrrrr@{}}
\toprule
 & \multicolumn{2}{c}{$10^6$ cells} & \multicolumn{2}{c}{$10^7$ cells} \\
Solver & Steps & Run [s] & Steps & Run [s] \\
\midrule
mumax3 3.12 (RK45) & 57\,887 & 180 & 58\,928 & 2\,099 \\
\texttt{jaxmag} Dopri5 + extrap & 57\,735 & 88.3 & 58\,226 & 785 \\
\texttt{jaxmag} implicit NDF (fused) & \textbf{1\,199} & \textbf{11.0} & \textbf{2\,161} & \textbf{112} \\
\texttt{jaxmag} NDF + block-Jacobi & 1\,202 & 12.4 & 2\,173 & 145.7 \\
\bottomrule
\end{tabular}
}
\end{table}

\begin{table}[htbp]
\centering
\caption{Quasistatic hysteresis sweep of the bilayer of
Tab.~\ref{tab:exchange_spring} ($10^6$ cells): $+2$ to \SI{-2}{T} in
\SI{1.01}{\micro s} (81 staircase segments of \SI{12.5}{ns}), one MUSICA
B200; pure integration time.  BJ = block-Jacobi preconditioner of the
short-range system, enforced.  \emph{vs.\ mumax3} = mumax3 run time
divided by the row's run time.}
\label{tab:hyst}
{\footnotesize
\begin{tabular}{@{}lrrr@{}}
\toprule
Solver & Steps & Run [h] & vs.\ mumax3 \\
\midrule
mumax3 3.12 (RK45) & 11\,627\,739 & 10.0 & 1$\times$ \\
\texttt{jaxmag} Dopri5 + extrap & 11\,607\,728 & 4.94 & 2.0$\times$ \\
\texttt{jaxmag} implicit NDF (fused) & 93\,389 & 0.75 & 13$\times$ \\
\texttt{jaxmag} NDF + BJ & \textbf{43\,316} & \textbf{0.31} & \textbf{32$\times$} \\
\bottomrule
\end{tabular}
}
\end{table}

\section{Software architecture}
\label{sec:architecture}

The \texttt{jaxmag} package is organized into four subpackages:

\begin{itemize}
\item \texttt{jaxmag.core}: Shared LLG right-hand side builder with
      field-term splitting (cheap vs.\ extrapolated terms),
      preconditioner for implicit solvers.
\item \texttt{jaxmag.fd}: FFT-based demagnetization with multi-GPU
      \texttt{shard\_map}, 7-point-stencil Laplacian exchange with
      harmonic-mean coupling at material interfaces, uniaxial and cubic
      magnetocrystalline anisotropy, bulk and interfacial DMI,
      ghost-point treatment of $A$ and $D$ jumps
      (\ref{app:ghost}).
\item \texttt{jaxmag.fe}: FMM-based demagnetization via jaxFMM,
      sparse P1 operators for exchange, uniaxial anisotropy and DMI
      (fused into a single matvec), nodal cubic anisotropy, tetrahedral P1
      mesh with Gmsh import.
\end{itemize}

Multi-GPU FE stray fields are provided by jaxFMM's sharded
evaluation~\cite{jaxfmm}.

The repository ships four curated examples --- \texttt{sp4},
\texttt{bilayer\_spring}, \texttt{string\_cylinder} and
\texttt{thermal\_langevin} --- and a \texttt{benchmarks/} directory
that reproduces the measurements of this paper.

The ODE solvers are provided by a separate, physics-agnostic
\texttt{jax-ode} package that solves generic $\dot{y} = f(t,y)$
systems.  It implements adaptive Dormand--Prince~5(4) with both fused
(\texttt{lax.while\_loop}) and Python-loop modes, PI-controlled
step-size adaptation, and an implicit NDF/BDF (orders 1--5) solver with
JIT-compiled GMRES/FGMRES.  The BDF solver accepts a generic
preconditioner protocol: a \texttt{setup(t, y)} method that returns
auxiliary data, and a \texttt{matvec\_kernel(v, y, aux, c)} that
applies the preconditioner.  For micromagnetics, the Suess~2002
matrix-free preconditioner~\cite{suess2002} implements this protocol
in \texttt{jaxmag.core}, approximating the exchange--anisotropy
Jacobian block (sparse on FE, stencil on FD) without ever assembling the Newton matrix and enabling GPU execution
(Tab.~\ref{tab:sp4}).

Figure~\ref{fig:activity} shows the activity diagram of a typical
simulation.  The backend choice (FD or FE) affects only the field
operators; the integrator choice (Dopri5 or BDF) and demag
extrapolation are orthogonal.  Kernel passing threads the
precomputed demag data as JIT function arguments, avoiding XLA
constant capture at any problem size.

\input{activity_diagram}

\section{Conclusions}
\label{sec:conclusions}

We have presented \texttt{jaxmag}, a unified micromagnetic framework
supporting both finite-difference and finite-element discretizations
through a common Python API.
The combination of demag extrapolation (reducing FFT evaluations
from 7 to 1 per Runge--Kutta step), a pad-as-you-go FFT path with real
kernels, and fused GPU integration (eliminating CPU--GPU
synchronization) integrates the $\mu$MAG Standard Problem~4 at
\SI{1}{\nano\meter} resolution $2.5\times$ faster than mumax3 on the
same GPU.
For stiff problems the matrix-free implicit NDF integrator needs
27--48$\times$ fewer steps than the explicit codes on a hard/soft bilayer
with full stray field and is up to $19\times$ faster than mumax3 in wall
time; over a \SI{1.01}{\micro s} hysteresis sweep the block-Jacobi
preconditioned NDF takes $268\times$ fewer steps and is $32\times$
faster (\SI{0.31}{h} vs.\ \SI{10.0}{h}), and its Krylov
iterations never touch the stray field.
On eight B200 GPUs the framework integrates $2.16\times10^{8}$ cells at
\SI{12.2}{\second} per nanosecond.

The unified interface enables direct comparison of FD and FE
discretizations on identical problems, facilitating convergence
studies and method validation.
The FE field operators are assembled once as sparse matrices, while the
implicit solver never assembles its Newton matrix,
and the entire codebase benefits from JAX's XLA compilation and
multi-device parallelism.

\section*{Declaration of generative AI and AI-assisted technologies}
During the preparation of this work the authors used the large language
model Claude (Anthropic) extensively, both for the implementation of
\texttt{jaxmag} and for drafting the text of this manuscript, in an
iterative human-in-the-loop workflow: the authors specified the
algorithms, numerical experiments and claims, and the iteratively
generated code and results were tested, to the best of the authors'
knowledge, through a combination of author review, automated
validation, and comparison against the reference codes and analytical
solutions described in the text.  After using this tool, the authors
reviewed and edited the content as needed and take responsibility for
the content of the published article.

\section*{Acknowledgments}

This research was funded in whole or in part by the Austrian Science
Fund (FWF) [grant DOIs 10.55776/I6267, 10.55776/PIN4281825,
10.55776/PIN1629824 and 10.55776/PAT3864023].
The computational results have been achieved in part using the Austrian
Scientific Computing (ASC) infrastructure, in particular the MUSICA
cluster (Vienna).

\section*{Code availability}

The \texttt{jaxmag} package (FD/FE framework) and all benchmark scripts
are available from the authors for non-commercial use upon reasonable
request.
The \texttt{jax-ode} solver library is available at
\url{https://gitlab.com/dietersuess/jax-ode} (ODE integrators), and the
fast multipole method, including the multi-GPU sharded evaluation, at
\url{https://gitlab.com/jaxfmm/jaxfmm}.
\texttt{jaxmag} can also be run interactively, without local
installation, at \url{https://micromagnetism.com}.

\appendix
\input{appendix_hardware}

\clearpage
\input{appendix_ghost}

\bibliographystyle{elsarticle-num}

\end{document}

%% file: activity_diagram.tex
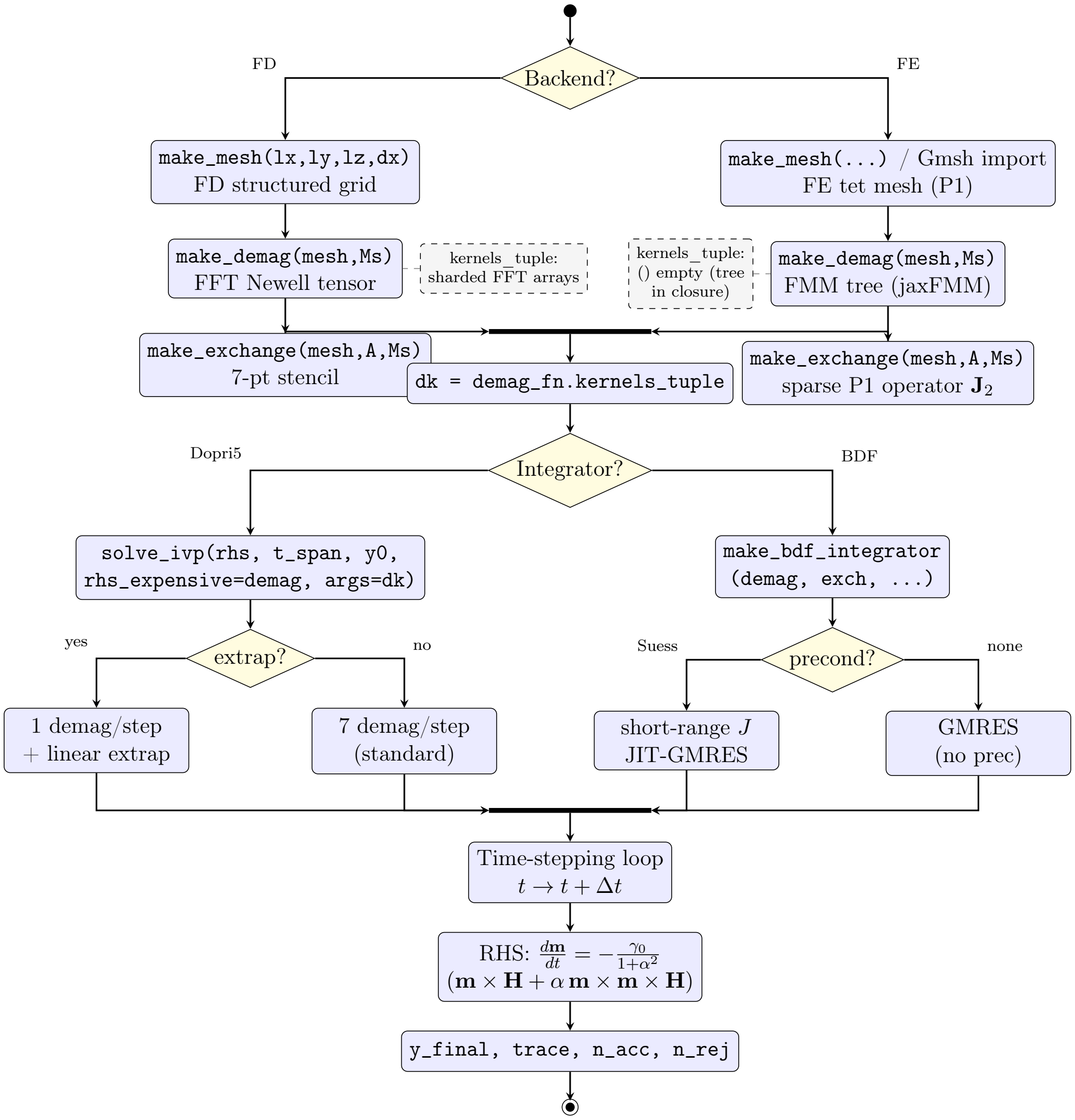
\begin{figure}[htbp]
\centering
\resizebox{\linewidth}{!}{%
\begin{tikzpicture}[
  node distance=0.6cm and 2.5cm,
  every node/.style={font=\small},
  start/.style={circle, draw, fill=black, minimum size=6pt, inner sep=0pt},
  stop/.style={circle, draw, fill=black, minimum size=6pt, inner sep=0pt,
               double, double distance=1.5pt},
  action/.style={rectangle, draw, rounded corners=3pt, minimum width=3.2cm,
                 minimum height=0.7cm, align=center, fill=blue!8},
  decision/.style={diamond, draw, aspect=2.2, minimum width=2cm,
                   align=center, fill=yellow!15, inner sep=1pt},
  fork/.style={rectangle, draw, fill=black, minimum width=2.8cm,
               minimum height=2pt, inner sep=0pt},
  note/.style={rectangle, draw, dashed, rounded corners=2pt, fill=gray!8,
               align=center, font=\scriptsize},
  arr/.style={->, >=stealth, thick},
]

\node[start] (start) {};

\node[decision, below=0.5cm of start] (backend) {Backend?};

\node[action, below left=0.8cm and 2cm of backend] (fd_mesh)
  {\texttt{make\_mesh(lx,ly,lz,dx)}\\FD structured grid};
\node[action, below=of fd_mesh] (fd_demag)
  {\texttt{make\_demag(mesh,Ms)}\\FFT Newell tensor};
\node[action, below=of fd_demag] (fd_exch)
  {\texttt{make\_exchange(mesh,A,Ms)}\\7-pt stencil};
\node[note, right=0.3cm of fd_demag] (fd_note)
  {kernels\_tuple:\\sharded FFT arrays};

\node[action, below right=0.8cm and 2cm of backend] (fe_mesh)
  {\texttt{make\_mesh(...)} / Gmsh import\\FE tet mesh (P1)};
\node[action, below=of fe_mesh] (fe_demag)
  {\texttt{make\_demag(mesh,Ms)}\\FMM tree (jaxFMM)};
\node[action, below=of fe_demag] (fe_exch)
  {\texttt{make\_exchange(mesh,A,Ms)}\\sparse P1 operator $\mathbf{J}_2$};
\node[note, left=0.3cm of fe_demag] (fe_note)
  {kernels\_tuple:\\() empty (tree\\in closure)};

\node[fork, below=3.8cm of backend] (merge1) {};

\node[action, below=0.5cm of merge1] (dk)
  {\texttt{dk = demag\_fn.kernels\_tuple}};

\node[decision, below=0.5cm of dk] (integrator) {Integrator?};

\node[action, below left=0.8cm and 1.8cm of integrator] (dopri)
  {\texttt{solve\_ivp(rhs, t\_span, y0,}\\
   \texttt{rhs\_expensive=demag, args=dk)}};
\node[decision, below=0.5cm of dopri] (extrap) {extrap?};
\node[action, below left=0.6cm and 0.5cm of extrap] (ext_yes)
  {1 demag/step\\+ linear extrap};
\node[action, below right=0.6cm and 0.5cm of extrap] (ext_no)
  {7 demag/step\\(standard)};

\node[action, below right=0.8cm and 1.8cm of integrator] (bdf)
  {\texttt{make\_bdf\_integrator}\\
   \texttt{(demag, exch, ...)}};
\node[decision, below=0.5cm of bdf] (prec) {precond?};
\node[action, below left=0.6cm and 0.3cm of prec] (suess)
  {short-range $J$\\JIT-GMRES};
\node[action, below right=0.6cm and 0.3cm of prec] (noprec)
  {GMRES\\(no prec)};

\node[fork, below=5.2cm of integrator] (merge2) {};

\node[action, below=0.5cm of merge2] (loop)
  {Time-stepping loop\\$t \to t + \Delta t$};

\node[action, below=0.5cm of loop] (rhs)
  {RHS: $\frac{d\mathbf{m}}{dt} = -\frac{\gamma_0}{1+\alpha^2}$\\
   $(\mathbf{m}\times\mathbf{H} + \alpha\,\mathbf{m}\times\mathbf{m}\times\mathbf{H})$};

\node[action, below=0.5cm of rhs] (result)
  {\texttt{y\_final, trace, n\_acc, n\_rej}};

\node[stop, below=0.5cm of result] (end) {};

\draw[arr] (start) -- (backend);
\draw[arr] (backend) -| node[above left, font=\scriptsize]{FD} (fd_mesh);
\draw[arr] (backend) -| node[above right, font=\scriptsize]{FE} (fe_mesh);
\draw[arr] (fd_mesh) -- (fd_demag);
\draw[arr] (fd_demag) -- (fd_exch);
\draw[arr] (fe_mesh) -- (fe_demag);
\draw[arr] (fe_demag) -- (fe_exch);
\draw[arr] (fd_exch) |- (merge1);
\draw[arr] (fe_exch) |- (merge1);
\draw[arr] (merge1) -- (dk);
\draw[arr] (dk) -- (integrator);
\draw[arr] (integrator) -| node[above left, font=\scriptsize]{Dopri5} (dopri);
\draw[arr] (integrator) -| node[above right, font=\scriptsize]{BDF} (bdf);
\draw[arr] (dopri) -- (extrap);
\draw[arr] (extrap) -| node[above left, font=\scriptsize]{yes} (ext_yes);
\draw[arr] (extrap) -| node[above right, font=\scriptsize]{no} (ext_no);
\draw[arr] (bdf) -- (prec);
\draw[arr] (prec) -| node[above left, font=\scriptsize]{Suess} (suess);
\draw[arr] (prec) -| node[above right, font=\scriptsize]{none} (noprec);
\draw[arr] (ext_yes) |- (merge2);
\draw[arr] (ext_no) |- (merge2);
\draw[arr] (suess) |- (merge2);
\draw[arr] (noprec) |- (merge2);
\draw[arr] (merge2) -- (loop);
\draw[arr] (loop) -- (rhs);
\draw[arr] (rhs) -- (result);
\draw[arr] (result) -- (end);

\draw[dashed, gray] (fd_note) -- (fd_demag);
\draw[dashed, gray] (fe_note) -- (fe_demag);

\end{tikzpicture}%
}
\caption{Activity diagram of the \texttt{jaxmag} simulation workflow.
Both FD and FE backends expose the same \texttt{make\_mesh},
\texttt{make\_demag}, \texttt{make\_exchange} API.
The integrator choice (Dopri5 or BDF) and demag extrapolation
are orthogonal to the backend choice.
Kernel passing (\texttt{dk}) threads demag arrays as JIT arguments.}
\label{fig:activity}
\end{figure}

%% file: appendix_hardware.tex
\section{Evaluation speed on different GPUs}
\label{app:hardware}

\paragraph{Hardware and software}
The run times in the main text were measured on the MUSICA cluster of
the Austrian Scientific Computing (ASC) infrastructure, on two node
types: 4$\times$~NVIDIA H100 (\SI{94}{GB}) per node, and
8$\times$~NVIDIA B200 (\SI{183}{GB}) per node with NVLink.
All \texttt{jaxmag} runs used JAX~0.10.2 on Python~3.12 with the
CUDA~12.9 stack (B200 nodes: cuBLAS~12.9.2, NVIDIA driver~595.71);
mumax3~3.12 used its \texttt{linux\_cuda12.9} build.  The measurements
of this appendix ran on rented single-GPU instances (vast.ai) with the
same software versions for the Python codes; note that driver and CUDA
minor versions vary between hosted cards, which can shift FFT-bound
timings by tens of percent.

The appendix benchmarks compare \texttt{jaxmag} across GPU generations.
To show how the stray-field evaluation of \texttt{jaxmag} compares with other
GPU codes across hardware generations, a reduced version of a common timing
suite (identical measurement code for all codes) was run on seven rented
GPUs (vast.ai, 12--13 October 2026; one GPU per instance, nothing else on the
card).  The quantity is the time of \emph{one right-hand-side evaluation} of the
LLG equation, i.e.\ exchange plus the full stray field (FFT, no extrapolation),
for Permalloy meshes of 2\,nm cells ($M_\mathrm{s}=8\times10^{5}$\,A/m,
$A=1.3\times10^{-11}$\,J/m, $\alpha=0.02$, $\mathbf{m}_0=(1,1,0)/\sqrt2$).
No setup time enters any number: the suite builds the demag kernel, compiles and
makes a first full evaluation before the clock starts; the reported value is the
minimum over five GPU-synchronized batches of at least five calls (and 0.25\,s)
each, in four to eight fresh processes per card.  magnum.np~2.2.0 and
NeuralMag~1.0.0 were measured with the unmodified suite, \texttt{jaxmag} with the
same measurement using the FFT path of this paper (pad- and crop-as-you-go
transforms, real \texttt{float32} kernels, no $z$ transform for single-layer
meshes).  mumax3~3.12 has no single-evaluation timer and is timed separately:
10 integrator steps first (kernel initialization, cuFFT plans, autotuning), a file
write, 500 RK45 steps, a second file write; the time between the two file
timestamps divided by 500 is the time per \emph{accepted} step (mumax3 does
not report rejected attempts, which slightly inflates its per-evaluation
value) and divided by 6 (torque evaluations
per RK45 step) the time per torque evaluation.  Its number therefore still
contains the integrator's own overhead (error estimate, step control) and one
file write, about one percent.  mumax3 is \texttt{float32} only.

\begin{table}[htb]
\centering
\caption{One right-hand-side evaluation on a $100^3$ cube of 2\,nm cells
  ($10^6$ cells), ms, minimum over repeated calls, single GPU.  Two numbers:
  \texttt{float32} / \texttt{float64} state and field arithmetic (the Newell
  tensor is always built in \texttt{float64}).  mumax3: per torque evaluation,
  see text.}
\label{tab:hw-cube1m}
{\footnotesize
\begin{tabular}{@{}lcccc@{}}
\toprule
GPU & magnum.np & NeuralMag & \texttt{jaxmag} & mumax3 \\
    & f32 / f64 & f32 / f64 & f32 / f64 & f32 \\
\midrule
B200 (183\,GB) & 1.88 / 2.39 & 0.99 / 1.64 & \textbf{0.64} / 1.10 & 0.69 \\
H200 NVL (141\,GB) & 2.11 / 3.44 & 1.19 / 2.42 & \textbf{0.93} / 1.67 & 0.92 \\
H100 SXM (80\,GB) & 2.26 / 3.75 & 1.52 / 2.83 & \textbf{0.93} / 1.81 & 0.93 \\
A100 SXM4 (80\,GB) & 3.70 / 6.50 & 2.34 / 4.48 & \textbf{1.64} / 3.14 & 1.48 \\
RTX PRO 6000 Blackwell (96\,GB) & 1.92 / 9.01 & 1.58 / 7.81 & \textbf{1.32} / 5.34 & 0.80 \\
L40S (48\,GB) & 3.30 / 14.93 & 2.87 / 11.85 & \textbf{2.27} / 8.52 & 1.25 \\
RTX 5090 (32\,GB) & 2.46 / 8.41 & 1.63 / 6.96 & \textbf{1.16} / 4.81 & 0.77 \\
\bottomrule
\end{tabular}
}
\end{table}

\begin{table}[htb]
\centering
\caption{B200, all five large meshes of the suite, \texttt{float32}, ms per
  evaluation (mumax3: per torque evaluation).}
\label{tab:hw-b200-meshes}
{\footnotesize
\begin{tabular}{@{}llcccc@{}}
\toprule
mesh & cells & magnum.np & NeuralMag & \texttt{jaxmag} & mumax3 \\
\midrule
cube $46^3$ & 97\,k & 1.61 & 0.19 & \textbf{0.13} & 0.18 \\
cube $100^3$ & 1.0\,M & 1.88 & 0.99 & \textbf{0.64} & 0.69 \\
cube $144^3$ & 3.0\,M & 3.97 & 2.69 & \textbf{1.71} & 1.84 \\
film $707\times707\times2$ & 1.0\,M & 3.36 & 2.51 & \textbf{0.74} & 1.22 \\
monolayer $1000\times1000\times1$ & 1.0\,M & 1.67 & 0.57 & \textbf{0.37} & 0.34 \\
\bottomrule
\end{tabular}
}
\end{table}

\begin{table}[htb]
\centering
\caption{A100 SXM4 80\,GB, same meshes as Tab.~\ref{tab:hw-b200-meshes},
  \texttt{float32}, ms per evaluation (mumax3: per torque evaluation).}
\label{tab:hw-a100-meshes}
{\footnotesize
\begin{tabular}{@{}llcccc@{}}
\toprule
mesh & cells & magnum.np & NeuralMag & \texttt{jaxmag} & mumax3 \\
\midrule
cube $46^3$ & 97\,k & 2.42 & 0.31 & \textbf{0.21} & 0.35 \\
cube $100^3$ & 1.0\,M & 3.70 & 2.34 & \textbf{1.64} & 1.48 \\
cube $144^3$ & 3.0\,M & 11.91 & 6.51 & \textbf{4.51} & 4.15 \\
film $707\times707\times2$ & 1.0\,M & 7.45 & 5.67 & \textbf{2.02} & 2.57 \\
monolayer $1000\times1000\times1$ & 1.0\,M & 2.59 & 1.29 & \textbf{1.17} & 0.74 \\
\bottomrule
\end{tabular}
}
\end{table}

On every card (Tab.~\ref{tab:hw-cube1m}; per-mesh data in Tabs.~\ref{tab:hw-b200-meshes}
and~\ref{tab:hw-a100-meshes}) \texttt{jaxmag} evaluates the right-hand side faster than
magnum.np (PyTorch-based) and NeuralMag~\cite{neuralmag} (PyTorch and
JAX backends), both with cuFFT demag.  Against mumax3
(CUDA, hand-written kernels) the picture depends on the hardware: on the
data-center cards (B200, H200, H100, A100) the two are within 12\,\% of each
other for the $10^6$-cell cube, and for the thin film \texttt{jaxmag} is
1.3--1.6$\times$ faster (the $z$ transform runs over the unpadded $x$/$y$
rows, which avoids most of the padding cost of the thin film; for the
one-layer monolayer, however, mumax3 is on par or faster); on the
workstation cards (RTX PRO 6000, L40S, RTX 5090) mumax3 is 1.5--1.8$\times$
faster for the cube.  In \texttt{float64} the workstation cards lose a factor
3.4--4.9 for all codes, where the data-center parts keep most of their speed.
The full per-mesh data for all cards, including multi-GPU scaling on
$4\times$~L40S (PCIe) and $2\times$~A100 (NVLink), are on the project web page.

%% file: appendix_ghost.tex
\section{Ghost-point treatment of $A$ and $D$ discontinuities in the FD backend}
\label{app:ghost}

Minimising the total energy with exchange constant $A(\mathbf{r})$ and
bulk DMI energy
$E_\mathrm{DMI} = \int_\Omega D\,\mathbf{m}\cdot(\nabla\times\mathbf{m})\,dV$
under the constraint $|\mathbf{m}|=1$ yields, with the
double-cross-product technique of Ref.~\cite{suess2023}, the interface
condition
\begin{equation}
  2A_1\frac{\partial\mathbf{m}_1}{\partial n} - D_1(\mathbf{u}\times\mathbf{m}_0)
  \;=\;
  2A_2\frac{\partial\mathbf{m}_2}{\partial n} - D_2(\mathbf{u}\times\mathbf{m}_0),
  \qquad
  \mathbf{u} = \mathbf{n},
  \label{eq:app-ghost-ifc}
\end{equation}
between two regions with constants $(A_1,D_1)$ and $(A_2,D_2)$ and unit
normal $\mathbf{n}$ pointing from region~1 to region~2, where
$\mathbf{m}_0$ is the magnetization on the interface.  A free surface is
the special case $A_2 = D_2 = 0$,
$2A\,\partial\mathbf{m}/\partial n = D\,(\mathbf{u}\times\mathbf{m})$;
for $D=0$ it reduces to the usual Neumann condition.
Equivalently, for the \emph{interfacial} (surface) DMI of
Sec.~\ref{sec:fd},
$E_\mathrm{DMI} = \int_\Omega D\,[\mathbf{m}\cdot\nabla m_z
- m_z\,(\nabla\cdot\mathbf{m})]\,dV$,
the identical conditions hold with
$\mathbf{u} = \hat{\mathbf{e}}_z\times\mathbf{n}$ --- the free-surface
case is the boundary condition of Rohart and
Thiaville~\cite{rohart2013}, and on faces normal to
$\hat{\mathbf{e}}_z$ (where $\mathbf{u}=\mathbf{0}$) only the exchange
condition remains.

On the FD grid a material interface coincides with a cell face, with the
adjacent cell centers $\mathbf{m}_-$ and $\mathbf{m}_+$ a half spacing
$\Delta/2$ on either side.  Introducing the ghost value $\mathbf{m}_0$
on the face and approximating the one-sided derivatives in
Eq.~\eqref{eq:app-ghost-ifc} by
$(\mathbf{m}_0-\mathbf{m}_-)/(\Delta/2)$ and
$(\mathbf{m}_+-\mathbf{m}_0)/(\Delta/2)$ gives the implicit equation
$\mathbf{m}_0 = \mathbf{w} + \gamma\,(\mathbf{u}\times\mathbf{m}_0)$
with
\begin{equation}
  \mathbf{w} = \frac{A_1\mathbf{m}_- + A_2\mathbf{m}_+}{A_1+A_2},
  \qquad
  \gamma = \frac{(D_1-D_2)\,\Delta}{4\,(A_1+A_2)},
\end{equation}
with $\mathbf{u}$ as above ($\mathbf{u} = \mathbf{n}$ bulk,
$\mathbf{u} = \hat{\mathbf{e}}_z\times\mathbf{n}$ interfacial; on faces
with $\mathbf{u} = \mathbf{0}$ the $\gamma$ term is absent).  The
closed-form solution, for both cases, is
\begin{equation}
  \mathbf{m}_0 = \frac{1}{1+\gamma^2}\Bigl[
      \mathbf{w}
      + \gamma\,(\mathbf{u}\times\mathbf{w})
      + \gamma^2\,\mathbf{u}\,(\mathbf{u}\cdot\mathbf{w})
    \Bigr].
  \label{eq:app-ghost-m0}
\end{equation}
The exchange and DMI stencils of the two cells adjacent to the face then
use $\mathbf{m}_0$ through the same one-sided differences, e.g.\
$\mathbf{m}''(-\Delta/2) \approx
\bigl[\,2(\mathbf{m}_0-\mathbf{m}_-)/\Delta
- (\mathbf{m}_--\mathbf{m}_{--})/\Delta\,\bigr]/\Delta$.

For $D_1 = D_2$ (and hence everywhere in homogeneous material)
$\gamma = 0$, and eliminating $\mathbf{m}_0$ recovers exactly the
standard three-point stencil with the harmonic-mean face coupling
$2A_1A_2/(A_1+A_2)$ of Sec.~\ref{sec:fd}.  The ghost treatment therefore
modifies the operator only on faces where $D$ jumps and at free
surfaces; $\mathbf{w}$-weights and $\gamma$ are precomputed per face at
setup, the correction remains a constant-coefficient linear stencil
confined to those planes, and the cost of the fused field kernel is
unchanged.  The scheme was validated against the analytic depinning
field of a Bloch wall pinned at a pure $D$ step ($A$, $K_1$, $J_\mathrm{s} = \mu_0 M_\mathrm{s}$
uniform, easy axis perpendicular to the wire): within the collinear 1D
model the pinned solution disappears in a saddle-node bifurcation at
exactly $H_\mathrm{dep} = |D_1-D_2|/(2 J_\mathrm{s} \delta)$, with
$\delta = \sqrt{A/K_1}$ the wall-width parameter.  The formula holds
quasistatically for $|D_1-D_2| < 2\sqrt{AK}$; for larger steps the wall
can escape through an azimuthal (chirality) rotation out of the
collinear manifold.